\documentclass[aps,pre,reprint,superscriptaddress,nofootinbib,floatfix]{revtex4-2}

\usepackage{amsmath}
\usepackage{amssymb}
\usepackage{graphicx}
\usepackage{bm}
\usepackage{booktabs}
\usepackage{xcolor}
\usepackage[hidelinks]{hyperref}

\definecolor{chemorow}{RGB}{255,242,204}

\newcommand{\Pecell} {\mathrm{Pe}_{\mathrm{cell}}}
\newcommand{\Peoxy}  {\mathrm{Pe}_{\mathrm{oxy}}}
\newcommand{\Sh}     {S}
\newcommand{\ez}     {\hat{\bm{e}}_z}
\newcommand{\bu}     {\bm{u}}
\newcommand{\bnabla} {\bm{\nabla}}
\newcommand{\vswim}  {\bm{v}_{\mathrm{swim}}}
\newcommand{\cstar}  {c_{*}}
\newcommand{\alphag} {\alpha_g}
\newcommand{\alphanab}{\alpha_{\nabla}}

\begin{document}

\title{Collective behavior of the ultrafast-swimming bacterium \textit{Thiovulum} builds plumes, fronts, and hollow funnels}

\author{Yujia Qi}
\thanks{yujiaqi@ucsb.edu, jvolland@ucsb.edu, kodio@ucsb.edu\protect\newline Y.Q.\ and G.A.S.\ contributed equally to this work.}
\affiliation{Department of Mechanical Engineering, University of California, Santa Barbara, California 93106, USA}

\author{George A. Schaible}
\affiliation{Department of Molecular, Cellular, and Developmental Biology, University of California, Santa Barbara, California 93106, USA}

\author{Trey Johnson}
\affiliation{Department of Mechanical Engineering, University of California, Santa Barbara, California 93106, USA}

\author{Alexander Cohen}
\affiliation{Department of Mathematics, Massachusetts Institute of Technology, Cambridge, Massachusetts 02139, USA}

\author{Erik Beahrs}
\affiliation{Department of Molecular, Cellular, and Developmental Biology, University of California, Santa Barbara, California 93106, USA}

\author{Fridtjof Brauns}
\affiliation{Max Planck Institute for the Physics of Complex Systems, 01187 Dresden, Germany}

\author{Jean-Marie Volland}
\thanks{yujiaqi@ucsb.edu, jvolland@ucsb.edu, kodio@ucsb.edu\protect\newline Y.Q.\ and G.A.S.\ contributed equally to this work.}
\affiliation{Department of Molecular, Cellular, and Developmental Biology, University of California, Santa Barbara, California 93106, USA}

\author{Ousmane Kodio}
\thanks{yujiaqi@ucsb.edu, jvolland@ucsb.edu, kodio@ucsb.edu\protect\newline Y.Q.\ and G.A.S.\ contributed equally to this work.}
\affiliation{Department of Mechanical Engineering, University of California, Santa Barbara, California 93106, USA}

\begin{abstract}
Bioconvection arises when cells heavier than water swim upward and crowd into a layer that becomes unstable and falls back in plumes. For gravitactic microorganisms that swim against the direction of gravity, bioconvection is well studied. In contrast, little is known when the cells also seek a preferred oxygen level. Here, we study suspensions of the free-swimming bacterium \textit{Candidatus} Thiovulum citatum. These bacteria prefer low oxygen, while at the same time consuming it. They thus form a narrow layer, or front, near the water surface. How such a front becomes unstable, and which of its structures need biology rather than physics alone, remains unclear. We confine the system in a Hele-Shaw chamber, allowing us to image and model the quasi-2D dynamics. We find three structures, each resulting from a different element of the cells' behavior. Plumes require only upward swimming. A model that ignores oxygen predicts how their wavelength changes with cell density and chamber geometry, and laying the chamber flat removes them but leaves the front. The front comes from the oxygen preference and rests where consumption balances diffusive supply, nearer the surface in denser suspensions. Funnels need the oxygen preference and gravitaxis, which holds the front in water richer in oxygen than the cells prefer. When that water sinks in a plume, the cells swim laterally out of it to avoid the high oxygen concentration pulled down from the surface, leaving a hollow funnel that carries oxygen down its core and cells down its sheets into anoxic water.
\end{abstract}

\maketitle

\begin{figure}[!tb]
  \centering
  \includegraphics[width=\columnwidth]{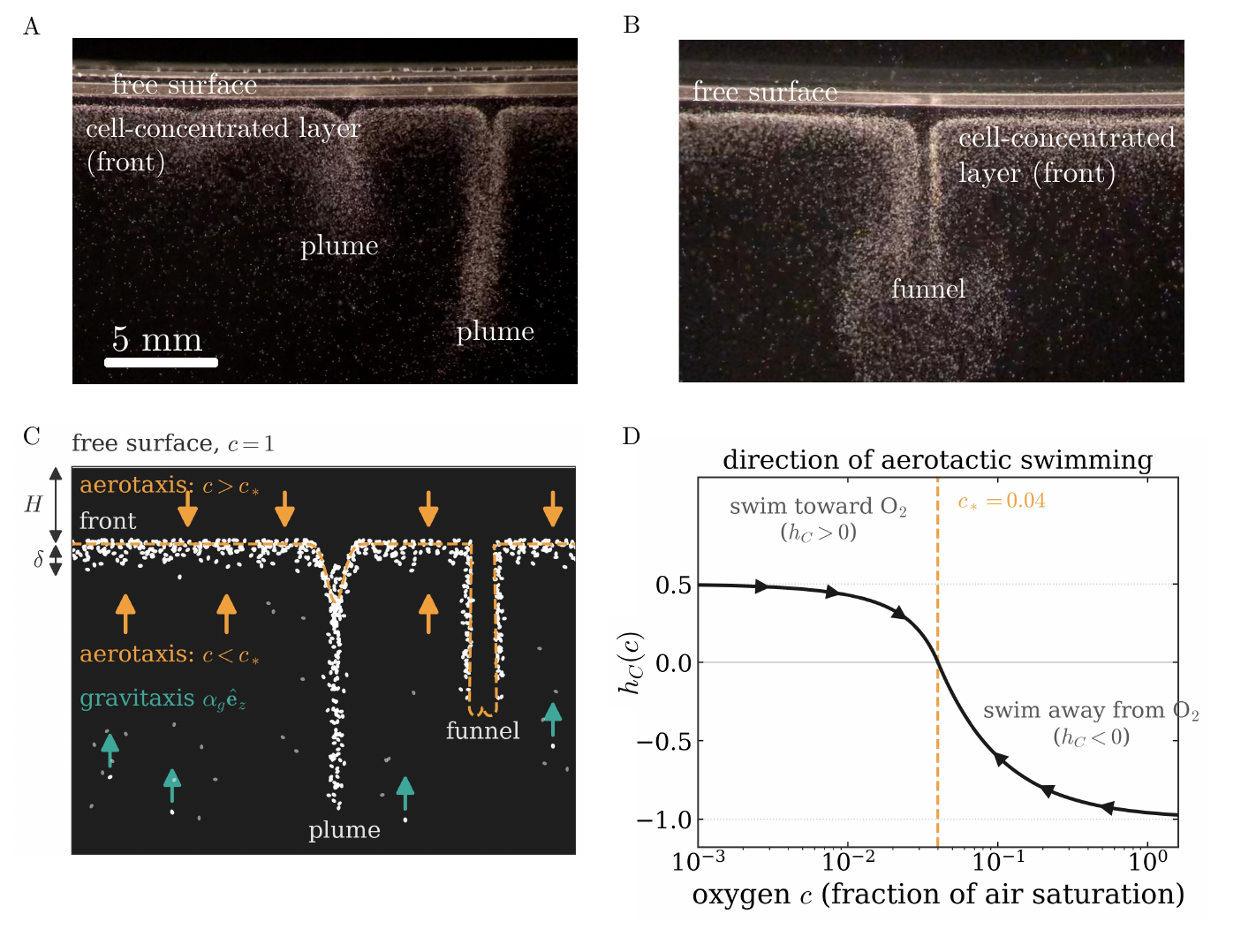}
\caption{\textbf{Bioconvection in a dense suspension of \textit{Thiovulum}, and the model it motivates.} \textbf{(A)} A suspension of free-swimming, untethered cells in a vertical Hele-Shaw chamber. The cells scatter light and appear bright against a dark background, so brightness tracks cell concentration. A bright, cell-concentrated layer, the front, runs along the top of the chamber, and narrow plumes descend from it through the clearer suspension below. The front lies only $\sim\!200\,\mu\mathrm{m}$ below the free surface, under $1\%$ of the chamber height, close enough to be mistaken for accumulation at the surface itself. Scale bar, $5\,\mathrm{mm}$. \textbf{(B)} A second suspension, shown at the same scale, in which the descending structure is a funnel rather than a plume: the cells line it as two thin sheets flanking a cell-free core. \textbf{(C)} Schematic of the model. Oxygen enters only through the free surface and is consumed by the cells, so its concentration falls with depth and the water well below the surface is anoxic. Because the cells are microaerophilic, seeking a preferred level $\cstar$ rather than the highest oxygen available, they swim down the gradient where $c>\cstar$ and up it where $c<\cstar$ (orange arrows), collecting from both sides onto the $c=\cstar$ contour to form the front. Gravitaxis drives them upward everywhere (teal arrows), independently of the oxygen gradient. Two descending structures are drawn, a plume and a funnel, together with the two lengths that decide where the front rests: the cell-free gap $H$ between the free surface and the top of the front, drawn much wider than in (A) for clarity, and the thickness $\delta$ of the front (\textit{SI Appendix}, Sec.~2.2). \textbf{(D)} How the direction of aerotactic swimming depends on oxygen. The aerotactic velocity of the cells carries the factor $h_C$ of Eq.~(\ref{eq:vswim}), plotted here against dissolved oxygen as a fraction of air saturation (logarithmic axis); its sign decides which way the cells swim along the oxygen gradient, and arrows along the curve mark that direction. $h_C$ changes sign at the preferred level $\cstar=0.04$: positive below it, where the cells swim up the gradient, and negative above it, where they swim down the gradient.}
  \label{fig:overview}
\end{figure}

Groups of organisms often organize into large-scale patterns that no single individual directs. In bird flocks and fish schools, these patterns are shaped both by how individuals respond to their neighbors, and by the flow of the air or water they move through, making it hard to tell which features come from biology and which from mechanics alone. The same question has long been asked of swimming microorganisms, whose suspensions rarely stay uniform but self-organize into complex patterns. Cells that swim upward on average gather into a layer that the fluid below cannot support because the cells are denser than water. That top-heavy stratification is unstable, and the dense layer drains downward in plumes: narrow, cell-rich columns sinking through the clearer suspension below (Fig.~\ref{fig:overview}A). This is the classic form of \emph{bioconvection}~\cite{wager1911vii,platt1961bioconvection}. It has been reported for more than a century in algae, ciliates, and bacteria, and it is a textbook case of how single-cell behavior organizes flow and structure on the population scale~\cite{pedley1992hydrodynamic,hill2005bioconvection,bees2020advances}. Such collective flows matter most where cells need resources that diffusion supplies slowly, as at the redox interfaces where many bacteria live~\cite{fenchel1998veil}.

Bioconvection requires only that cells keep swimming \emph{upward}. Why they do so varies, and each cause is a \emph{taxis}, swimming whose direction is decided by a physical or chemical cue. For bottom-heavy cells, such as the alga \textit{Chlamydomonas}, the cue is gravity, which pulls on the heavier rear of each cell, turning it upright, and the cells swim upward (gravitaxis)~\cite{pedley1988growth,williams2011tale}. Other cells sense cues in their surroundings and steer by them: algae such as \textit{Euglena} swim toward weak light (phototaxis)~\cite{williams2011tale}, and bacteria such as \textit{Bacillus subtilis} swim up a gradient of dissolved oxygen (aerotaxis)~\cite{menolascina2017logarithmic}. In flowing water, the orientation of bottom-heavy cells also depends on how the flow speed varies from place to place: these variations exert a viscous torque on each cell that competes with the torque from gravity, and the balance turns the cells toward regions where the water is sinking (gyrotaxis)~\cite{pedley1988growth,williams2011tale}. The cells collecting in the sinking water make it heavier, so it sinks faster; gyrotaxis can thus focus cells into plumes without a top-heavy layer forming first~\cite{kessler1985hydrodynamic,pedley1988growth,williams2011tale}. For the classical instability, it does not matter which taxis drives the upward swimming: the pattern comes from the top-heavy layer that upward swimming builds, and from how that layer breaks up~\cite{hill2005bioconvection}. Linear stability analysis of bioconvection equations~\cite{childress1975pattern} predicts the wavelength of the pattern at onset to within an order of magnitude of experiment~\cite{pedley1988growth,hill1989growth,bees1997wavelengths,bees1998linear}.

Unlike gravity or light, oxygen is consumed by the cells that respond to it. Where cells accumulate, their consumption reshapes the oxygen field by which they navigate, thus coupling oxygen, cell density, and flow. Studies of oxygen-driven bioconvection have focused almost entirely on bacteria that climb monotonically toward more oxygen~\cite{hillesdon1996bioconvection,menolascina2017logarithmic}. Bacteria of this kind, such as \textit{Bacillus subtilis}, crowd against the free surface, where the top-heavy layer breaks up into plumes~\cite{czirok2000bioconvective,dombrowski2004self,tuval2005bacterial}. Continuum descriptions have been developed for this case, combining oxygen diffusion, consumption, and aerotaxis with the flow that cells drive~\cite{hillesdon1995development,hillesdon1996bioconvection}.

Cells that climb monotonically toward more oxygen are not, however, the common case~\cite{taylor1999aerotaxis,mazzag2003model}. Many bacteria are instead \emph{microaerophilic}: they are repelled by oxygen both above and below a preferred level (Fig.~\ref{fig:overview}D), holding at an intermediate level rather than climbing to the highest available. In unstirred water, oxygen reaches the cells only by diffusion from the air--water surface, so cell consumption of oxygen leaves a gradient that falls with depth. The preferred oxygen level lies somewhere along it, and the cells collect there in a dense \emph{aerotactic band} (Fig.~\ref{fig:overview}C). The band is maintained by the balance between aerotaxis and oxygen consumption alone and requires nothing that the cells secrete. It forms at a depth that depends on the cells' own oxygen demand, so where the band sits carries information about how fast the cells consume oxygen~\cite{adler1966chemotaxis,taylor1999aerotaxis,mazzag2003model}. The band itself has been modeled in detail, for example in \textit{Azospirillum brasilense}~\cite{mazzag2003model} and in magnetotactic bacteria~\cite{detcheverry2025}, but almost always in one dimension and with the fluid at rest, in suspensions dilute enough to leave it that way. Where such a band has been coupled to a flow, the flow has been driven by the cells' flagella, whether the cells are tethered in a veil~\cite{fenchel1998veil,CoganWolgemuth2005} or placed in a magnetic field~\cite{detcheverry2025}, not by the band's own weight initiating an instability. How such a band collapses under its own weight has therefore not been examined.

\textit{Thiovulum} gets its energy by oxidizing sulfide with oxygen, and lives where both are available, at the oxic--anoxic interface near sulfidic sediments or microbial mats, mostly in marine but also in freshwater systems~\cite{fenchel1998veil,bizic2023cave}. Unlike \textit{Escherichia coli} and many other bacteria, which reorient by running and tumbling, \textit{Thiovulum} steers continuously along oxygen gradients~\cite{thar2001true}. The cells are microaerophilic, seeking an oxygen level of roughly $4\%$ of air saturation regardless of the sulfide concentration~\cite{fenchel1994motility,thar2001true}, so they gather into the aerotactic band where their preferred oxygen level lies. They are also gravitactic (Fig.~\ref{fig:overview}C), held pointing upward by the offset between center of mass and center of buoyancy~\cite{pedley1992hydrodynamic} that the sulfur globules concentrated at the rear of the cell create~\cite{Petroff2015conv}. \textit{Thiovulum} cells are, however, $11$--$13\,\mu\mathrm{m}$ across, which is ten times the size of the species previous models were built around, so the aerotactic band they form is dense enough to go unstable under its own weight, precisely the case the existing aerotactic band models set aside. We call this moving, unstable band the \emph{front}.

In \textit{Thiovulum}, the aerotactic band has been mostly studied in the mucous ``veil'' that \textit{T.~majus} builds at oxic--anoxic interfaces, a sheet of secreted mucus anchored to the sediment or other surfaces, with the cells attached to it~\cite{fenchel1998veil,CoganWolgemuth2005}. These veils have long made \textit{Thiovulum} a promising potential model for collective behavior in bacteria, but due to the lack of cultured species, the research has been limited to few studies relying on environmental samples and often without precise taxonomic identification of the organism~\cite{fenchel1998veil,Petroff2014}. We work instead with a dense suspension of \emph{free-swimming}, untethered cells of the first stably cultivated \textit{Thiovulum}, \textit{Candidatus} Thiovulum citatum strain ST-3 (hereafter \textit{Thiovulum}), the fastest bacterium known~\cite{schaible2026fastest}. Its cells are large and fast enough that the macroscopic structures they build form within minutes and can be seen by the unaided eye. We study the suspension in a vertical Hele-Shaw chamber (Fig.~\ref{fig:overview}A,B), where the thin gap makes the flow quasi-two-dimensional. The effectively 2-D chamber shows a sectional view of a structure the cells also build in three dimensions (Movie~S1). A laser-sheet section through a culture in a large aquarium shows the same front and funnels (Fig.~\ref{fig:funnel_transport}A) as the Hele-Shaw chamber (Fig.~\ref{fig:overview}B), so the two-dimensional chamber, and the two-dimensional model built on it, capture which structures the cells build in three dimensions.

Here, we build a continuum model of \textit{Thiovulum}, whose cells are both microaerophilic and gravitactic, consuming the oxygen by which they navigate and driving a convective flow by their own weight. We study this model by linear stability analysis and direct simulation alongside experiments, made possible by the stable culture, that both inform and test the model. Three structures appear in the model --- plumes (Fig.~\ref{fig:overview}A), a climbing front (Fig.~\ref{fig:chemo_all}), and hollow funnels (Fig.~\ref{fig:overview}B, Fig.~\ref{fig:funnel_transport}A) --- each requiring a different element of the cells' behavior, and all three are seen in experiment. We add these elements one at a time, so that each structure can be traced to the element that produces it: upward swimming alone accounts for the plumes (Sec.~\ref{sec:plumes}), aerotaxis toward a preferred oxygen level for the climbing front (Sec.~\ref{sec:front}), and gravitaxis acting on that preference for the funnels (Sec.~\ref{sec:funnel}). Adding the elements one at a time also separates what fluid mechanics alone produces from what needs the cells' biology. In particular, it tests whether funnels arise from \textit{Thiovulum}'s combination of a preferred oxygen level and gravitaxis.

A front that moves up the oxygen gradient has been described before, but there the cells go on to tether themselves into a veil~\cite{Petroff2014,Petroff2015conv}; here the front climbs against gravity with nothing tethered, from the microaerophilic response alone, and sheds descending structures as it goes. To the best of our knowledge, the hollow funnel we observe (Fig.~\ref{fig:overview}B) has not been reported or predicted, in \textit{Thiovulum} or in any other bioconvecting suspension: every descending structure described so far has had a cell-rich interior~\cite{metcalfe2001,kuznetsov2004,chertock2012}. Neither structure relies on features specific to \textit{Thiovulum}, so we expect that other gravitactic microorganisms with a preferred oxygen level form climbing fronts and funnels as well, provided their suspensions are dense enough for the front to go unstable.

\section{Model}\label{sec:model}
We model the flow in the Hele-Shaw chamber as two-dimensional, on the domain $(x,z)\in[0,L_x]\times[0,L_z]$, with $x$ periodic and $z$ vertical, increasing upward against gravity. Three fields evolve with position $\bm{x}=(x,z)$ and time $t$: the gap-averaged fluid velocity $\bu$, the bacterial cell concentration $n$, and the dissolved oxygen $c$. The cells are advected by the flow $\bu$ and swim in addition, with a swimming velocity $\vswim$ that combines gravitactic and aerotactic contributions. We non-dimensionalize using $V_c$, the characteristic (maximum) aerotactic swimming speed of the cells, as the velocity scale, and the container height $L_z$ as the length scale, so the dimensionless domain has $L_z=1$. The dimensionless numbers that result are collected in Table~\ref{tab:params}; the characteristic scales and the full non-dimensionalization are given in \textit{SI Appendix}, Sec.~1.5. All quantities below are dimensionless. In the Hele-Shaw approximation, the velocity, averaged across the thin gap between the plates, satisfies a Darcy--buoyancy relation for the pressure $p$:
\begin{equation}\label{eq:velocity}
  \bu(\bm{x},t) = -\frac{1}{\Sh}\Bigl(
    \bnabla p
    + \underbrace{n\,\ez}_{\text{buoyancy}}
  \Bigr), \qquad
  \nabla^2 p + \partial_z n = 0.
\end{equation}
The cell and oxygen concentration fields evolve as
\begin{align}
  \partial_t n(\bm{x},t) &=
    \underbrace{\frac{1}{\Pecell}\nabla^2 n}_{\text{diffusion}}
    - \underbrace{\bnabla\cdot\!\bigl[n\bigl(\bu+\vswim\bigr)\bigr]}_{\substack{\text{advection}\\\text{+ swimming}}},
    \label{eq:cell}\\[2.5ex]
  \partial_t c(\bm{x},t) &=
    \underbrace{\frac{1}{\Peoxy}\nabla^2 c}_{\text{diffusion}}
    - \underbrace{\bnabla\cdot\!\bigl(\bu\,c\bigr)}_{\text{advection}}
    - \underbrace{\Lambda\,n\,c}_{\substack{\text{oxygen}\\\text{consumption}}}.
    \label{eq:oxygen}
\end{align}
Eqs.~(\ref{eq:cell})--(\ref{eq:oxygen}) follow the chemotaxis--diffusion framework of Keller and Segel~\cite{Keller1970}, here with the cue field consumed by the cells~\cite{keller1971traveling} and the whole system coupled to the flow through $\bu$.
The swimming velocity combines gravitaxis and Hill-function aerotaxis:
\begin{equation}\label{eq:vswim}
  \vswim =
  \overbrace{\alphag\,\ez}^{\text{gravitaxis}}
  + \overbrace{
      \underbrace{\frac{\cstar-c}{|\cstar-c|+\cstar}}_{h_C(c)}\,
      \underbrace{\frac{\bnabla c}{|\bnabla c|+\alphanab}}_{h_\nabla(\bnabla c)\,\hat{\bnabla}c}
    }^{\text{aerotaxis}} .
\end{equation}
Here $\hat{\bnabla}c=\bnabla c/|\bnabla c|$ is the unit vector along the oxygen gradient, and $h_C(c)$ and $h_\nabla(\bnabla c)$ are functions of the local oxygen field, with oxygen and its gradient as variables; below we write them as $h_C$ and $h_\nabla$ for short.
Eqs.~(\ref{eq:velocity})--(\ref{eq:oxygen}) are derived in \textit{SI Appendix}, Sec.~1. We examine the physical meaning of the dimensionless numbers appearing in them below.

The sedimentation number, $S$, in Eq.~(\ref{eq:velocity}),
\begin{equation}
  \Sh = \frac{V_c}{V_\text{sed}}
      = \frac{12\,\mu\,V_c}{b^{2}\,n_0\,V_\text{cell}\,\Delta\rho\,g},
\end{equation}
compares the aerotactic swimming speed $V_c$ to the Hele-Shaw sedimentation speed $V_\text{sed}=b^{2}\,n_0\,V_\text{cell}\,\Delta\rho\,g/(12\mu)$ that buoyancy alone would produce at the reference cell number density $n_0$. Here $b$ is the Hele-Shaw gap width, $V_\text{cell}$ the volume of a single cell, $\Delta\rho$ the excess mass density of a cell over the surrounding fluid, $\mu$ the fluid viscosity, and $g$ the gravitational acceleration. The product $n_0 V_\text{cell}\Delta\rho$ is the buoyant excess mass density of the suspension and $b^{2}/(12\mu)$ is the Hele-Shaw mobility, so $V_\text{sed}$ is the Darcy settling speed that this excess density drives through the thin gap. The smaller $\Sh$, the more strongly sedimentation overpowers directed swimming. The top-heavy layer built up by upward swimming can then no longer be held stable, and it breaks up into bioconvective plumes.

The cell P\'eclet number in Eq.~(\ref{eq:cell}),
\begin{equation}
  \Pecell = \frac{V_c L_z}{D_\text{cell}},
\end{equation}
measures directed cell swimming, at the typical aerotactic speed $V_c$, against undirected spread by random motility, with $D_\text{cell}$ the effective cell diffusivity. Under the microscope, \textit{Thiovulum} swims in straight lines and randomizes its direction only when it hits a wall; in a Hele-Shaw chamber the nearest walls are the plates, so its persistence length is the gap width $b$. This gives $D_\text{cell}\sim bV_c$ and collapses $\Pecell$ to the geometric aspect ratio $L_z/b$ (\textit{SI Appendix}, Sec.~2.1). The larger $\Pecell$, the weaker cell diffusion is relative to directed swimming, so the harder it is to erase the concentration gradients that swimming builds up and the finer the structure the suspension can sustain.

The oxygen P\'eclet number in Eq.~(\ref{eq:oxygen}),
\begin{equation}
  \Peoxy = \frac{V_c L_z}{D_\text{oxy}},
\end{equation}
compares advective oxygen transport to molecular diffusion (diffusivity $D_\text{oxy}$) over the container height. Because $D_\text{oxy}\ll D_\text{cell}$, $\Peoxy$ is far larger than $\Pecell$ ($10^3$--$10^5$ versus $50$--$300$). Oxygen is therefore carried passively by the flow and by the cells' own aerotactic aggregation, and it diffuses appreciably only across thin fronts, whose thickness we quantify in \textit{SI Appendix}, Sec.~2.2. The accompanying consumption rate $\Lambda=\lambda_\text{dim}\,n_0 L_z/V_c$, with $\lambda_\text{dim}$ the dimensional per-cell oxygen uptake coefficient, sets how fast cells deplete oxygen relative to its advective resupply.

Finally, Eq.~(\ref{eq:vswim}) contains the swimming parameters. $\alphag = V_g/V_c$ is the ratio of the intrinsic upward gravitactic speed $V_g$ to the aerotactic speed scale. The factor $h_\nabla$ saturates the swimming speed at large gradients, keeping the swimming velocity bounded where the oxygen gradient is sharp, with $\alphanab$ the gradient magnitude at which $h_\nabla=0.5$.

The remaining factor $h_C(c)$ is a saturating function of oxygen that changes sign across $c=\cstar$, steering cells toward the preferred oxygen level $\cstar$ from either side (Fig.~\ref{fig:overview}D). Oxygen is non-dimensionalized by its atmospheric (air-saturation) concentration, so $\cstar=0.04$ specifies a preferred level at $4\%$ of atmospheric oxygen, well below air saturation. The response is not symmetric about $\cstar$: $h_C$ saturates at $-0.96$ at air saturation but at only $0.5$ in anoxic water, so within the model cells retreat from oxygen-rich fluid about twice as fast as they climb toward oxygen from below. We adopt this form for its qualitative behavior; the asymmetry is a property of the function we chose and not a measured one, a point we return to in the Discussion.

\begin{table}[!hb]
\centering
\caption{Dimensionless parameters.
\colorbox{chemorow}{\strut Yellow}: aerotaxis.}
\label{tab:params}
\setlength{\fboxsep}{0pt}
\renewcommand{\arraystretch}{1.15}
\newcommand{\prow}[2]{\makebox[1.5cm]{#1}\parbox[t]{0.74\columnwidth}{\raggedright #2\strut}}
\begin{tabular}{@{}l@{}}
\toprule
\prow{\textbf{Symbol}}{\textbf{Physical meaning}} \\
\midrule
\prow{$\Pecell$}{Cell swimming/diffusion ratio, $\approx L_z/b$} \\
\prow{$\Sh$}{Cell swimming/sedimentation speed ratio, $V_c/V_{\mathrm{sed}}$} \\
\colorbox{chemorow}{\begin{tabular}{@{}l@{}}
\prow{$\Peoxy$}{O$_2$ advection/diffusion ratio, $V_cL_z/D_{\mathrm{oxy}}$} \\
\prow{$\Lambda$}{O$_2$ consumption rate/advective transport rate, $\lambda_{\mathrm{dim}}\,n_0 L_z/V_c$} \\
\prow{$\alphag$}{Gravitaxis/aerotaxis speed ratio, $V_g/V_c$} \\
\prow{$\cstar$}{Preferred O$_2$ level (aerotaxis on/off threshold), $\cstar = 0.04$} \\
\prow{$\alphanab$}{Gradient sensitivity threshold (sets sharpness of $h_\nabla$)}
\end{tabular}} \\
\bottomrule
\end{tabular}
\end{table}

\section{Upward swimming alone predicts how the instability depends on cell density and container geometry}\label{sec:plumes}

We first ask how much of the observed behavior follows from persistent upward swimming alone. Before the pattern forms, the suspension is still stratified, and with oxygen entering only through the top surface its gradient in the bulk is vertical, so aerotaxis and gravitaxis point the same way there; the instability then depends on the resulting upward bias rather than on which taxis produces it. We find that upward swimming, combined with advection of the cells by the flow, already reproduces \emph{qualitatively} how the instability strength --- the plume wavelength and the rate at which plumes appear --- varies with cell density and container geometry.

\subsection{Linear stability analysis}

The swimming velocity is therefore reduced to upward swimming alone, and no oxygen field is carried,
\begin{equation}\label{eq:vswim_grav}
  \vswim = \ez ,
\end{equation}
with the swimming speed normalized to unity. Because the cells are denser than water, this swimming pumps them against gravity while diffusion spreads them back down; the balance is a top-heavy base state, an exponential profile concentrated near the free surface,
\begin{equation}\label{eq:basestate}
  \bar{n}(z) = \frac{\Pecell\,e^{\Pecell z}}{e^{\Pecell}-1}.
\end{equation}
A normal-mode perturbation $\tilde{n}\,e^{ikx+\sigma t}$ of this profile yields a generalized matrix eigenvalue problem (Chebyshev discretization in $z$; see \textit{SI Appendix}, Sec.~3). For each parameter pair $(\Sh,\Pecell)$ we extract the fastest-growing mode, whose growth rate $\sigma_{\max}$ measures how quickly the instability sets in and whose horizontal wavenumber $k_{\max}$ sets the predicted plume wavelength, $\lambda=2\pi/k_{\max}$; across a chamber of width $L_x$, this wavelength corresponds to $N=L_x/\lambda$ plumes.

With the meanings the two dimensionless numbers carry in the Model, the analysis predicts that the instability strengthens as $\Sh$ decreases and $\Pecell$ increases: the growth rate $\sigma_{\max}$ rises and the wavelength $\lambda$ shortens. Weaker resistance to sedimentation and weaker cell diffusion each leave the top-heavy layer less able to hold itself together.

We validate this prediction against direct numerical simulation of the full nonlinear equations across both parameters (\textit{SI Appendix}, Fig.~S1): the predicted plume number tracks the simulated value closely as either $\Sh$ or $\Pecell$ is varied, and the maximum growth rate $\sigma_{\max}$ shows the same dependence over the same ranges, confirming that the fastest-growing linear mode controls the plume spacing that ultimately emerges.

To test it experimentally we exploit the definitions $\Sh \propto 1/(b^{2}n_0)$ and $\Pecell \approx L_z/b$, which tie the two dimensionless numbers to three easily varied quantities: cell density $n_0$ sets $\Sh$ alone, chamber height $L_z$ sets $\Pecell$ alone, and the gap width $b$ sets both. Density and height thus give clean tests of one dimensionless number at a time, in which raising either should strengthen the instability. Widening $b$ instead lowers $\Sh$ and $\Pecell$ together, with opposing effects on stability whose net sign only the full stability analysis can resolve.

\begin{figure*}[!tb]
  \centering
  \includegraphics[width=\textwidth]{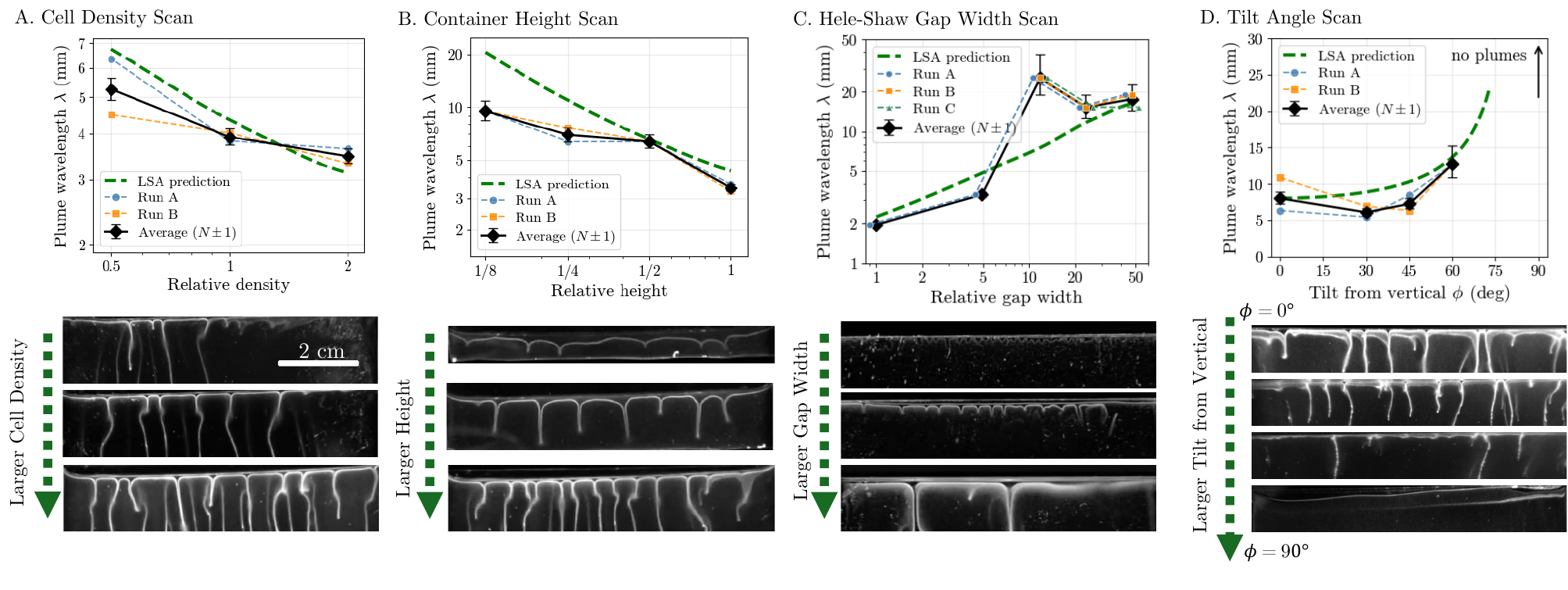}
\caption{\textbf{Upward swimming alone captures how the plume wavelength varies with cell density, chamber height, gap width, and tilt.} All chambers were filled with deoxygenated water, so that oxygen entered only through the free surface. Each panel shows the plume wavelength $\lambda$ predicted by linear stability analysis (dashed green curve) against the experimentally measured wavelength for one swept quantity, with representative frames of the fully developed plume pattern below each plot, arranged top-to-bottom in order of increasing value of that quantity. The measured wavelength is the chamber width, $L_x=7.6\,\mathrm{cm}$, divided by the number of plumes $N$ counted across it, $\lambda=L_x/N$, and the predicted wavelength is converted in the same way; error bars show the change in $\lambda$ if the count is off by one plume ($N\pm1$). Colored symbols mark individual runs and black diamonds their average: two runs in (A), (B), and (D); in (C), three runs at the three widest gaps and one run each at the two narrowest gaps. All photographs are shown at the same scale; the $2\,\mathrm{cm}$ scale bar in (A) applies to all of them. \textbf{(A) Cell-density scan}, against the relative density $n_0/n_{0,\mathrm{ref}}$. Only $\Sh\propto1/n_0$ changes, from $\Sh=2$ at $n_0/n_{0,\mathrm{ref}}=0.5$ to $\Sh=0.5$ at $n_0/n_{0,\mathrm{ref}}=2$; $\Pecell=50$ is fixed. \textbf{(B) Height scan}, against the relative height $L_z/L_{z,\mathrm{ref}}$. Only $\Pecell\propto L_z$ changes, from $\Pecell\approx6$ at $L_z/L_{z,\mathrm{ref}}=0.125$ to $\Pecell=50$ at $L_z/L_{z,\mathrm{ref}}=1$; $\Sh=1$ is fixed. It is also the only scan in which the aspect ratio $L_x/L_z$ changes. \textbf{(C) Gap-width scan}, against the relative gap width $b/b_{\mathrm{ref}}$. Both dimensionless numbers change together and in opposition, since $\Pecell=L_z/b$ and $\Sh\propto(b_{\mathrm{ref}}/b)^2$: from $\Pecell\approx79$, $\Sh=1$ at $b=0.127$~mm to $\Pecell\approx1.7$, $\Sh\approx4\times10^{-4}$ at $b=6.0$~mm. \textbf{(D) Tilt-angle scan}, against the tilt from vertical $\phi$, so that $\phi=0^\circ$ is the vertical chamber and $\phi=90^\circ$ the chamber lying flat. The curve uses $\Sh(\phi)=\Sh_0/\cos\phi$ (Eq.~(\ref{eq:Stilt})) with $\Pecell=50$ and the swimming speed held fixed at every angle. $\Sh_0$ is not computed from the cell density and gap but fitted to the measured wavelength at $\phi=0$ ($\Sh_0=2.5$), so the curve passes through that point by construction. The arrow at $\phi=90^\circ$ marks the flat chamber, where no plumes form and the wavelength is unbounded.}
  \label{fig:sweeps}
\end{figure*}

\subsection{Varying cell density, chamber height, gap width, and tilt confirms the predicted trends} To keep these experiments a clean test of upward swimming, each chamber was filled with strictly deoxygenated water, so that oxygen could enter only by diffusion through the free surface at the top. Confining the oxygen supply to the top makes its concentration decrease with depth, so the cells' aerotactic response drives them upward, toward the surface, in the same direction as their gravitactic response. The net swimming bias is then purely upward, exactly the element the stability analysis assumes.

All three predictions hold (Fig.~\ref{fig:sweeps}A--C). Increasing the cell density shortens the wavelength from $\sim\!5.3$ to $\sim\!3.5\,\mathrm{mm}$ (Fig.~\ref{fig:sweeps}A; Movie~S2), and increasing the chamber height shortens it from $\sim\!9.5$ to $\sim\!3.5\,\mathrm{mm}$ (Fig.~\ref{fig:sweeps}B; Movie~S3). Both move in the predicted direction, and the photographs below each panel show the plumes packed visibly closer together as the swept parameter grows. The gap-width sweep resolves the ambiguous case, in which widening $b$ lowers $\Sh$ and $\Pecell$ together and their effects on the instability oppose each other: increasing $b$ from $0.127$ to $6.0\,\mathrm{mm}$ lengthens the wavelength from $\sim\!2$ to $\sim\!18\,\mathrm{mm}$ (Fig.~\ref{fig:sweeps}C; Movie~S4). In all three sweeps the predicted wavelength changes in the same direction as the measured one, and the predicted growth rate $\sigma_{\max}$ varies with the experimental inverse formation time $1/\tau$ in the same direction (\textit{SI Appendix}, Fig.~S2).

Finally we test the effects of gravity by tilting the chamber away from vertical by an angle $\phi$, rotating it about the horizontal $x$ axis so that the plane of the plates leans toward the table and lies flat at $\phi = 90^\circ$ (Fig.~\ref{fig:sweeps}D; Movie~S5). Nothing else about the suspension or the chamber changes. The gap-confined flow of Eq.~(\ref{eq:velocity}) responds only to the component of gravity lying in the plane of the plates, $g\cos\phi$, so the Darcy settling speed falls as $V_\text{sed}\propto\cos\phi$ and the sedimentation number rises as
\begin{equation}\label{eq:Stilt}
  \Sh(\phi) = \frac{\Sh_0}{\cos\phi},
\end{equation}
with $\Sh_0$ its value at the vertical. We do not calculate $\Sh_0$ from the cell density and the gap but fit it to the measured wavelength at $\phi = 0$, which gives $\Sh_0 = 2.5$. Since larger $\Sh$ weakens the instability, buoyancy on its own predicts a wavelength that grows steadily with tilt and becomes unbounded once the chamber is horizontal, where no plumes form. The measurements follow it over most of the range: the wavelength grows from $\sim\!8\,\mathrm{mm}$ at the vertical to $\sim\!13\,\mathrm{mm}$ at $60^\circ$, and the plumes thin along the way (Fig.~\ref{fig:sweeps}D).

The measurements depart from the curve at intermediate angles: at $30^\circ$ and $45^\circ$ the wavelength falls below its value at $\phi=0$ before growing again, a non-monotonicity that $\Sh_0/\cos\phi$ alone cannot produce. We take up in the Discussion what can shorten the wavelength at these angles.

Cell accumulation and instability separate most cleanly in the horizontal chamber. At $\phi = 90^\circ$ the suspension is held between the horizontal plates by surface tension, and the cells still swim up the oxygen gradient and gather into a dense front, just as they do when the chamber is vertical. But gravity now points across the gap, where the walls forbid any flow, and the in-plane density gradient the front carries is perpendicular to it, so the buoyancy term in Eq.~(\ref{eq:velocity}) vanishes, however the cells are distributed. The bottom frame of Fig.~\ref{fig:sweeps}D shows the outcome: two bright lines, the upper one the free surface and the lower one the cell front beneath it, with nothing descending from the front. The horizontal chamber shows that the front and the plumes it sheds have separate causes: the front is built by the cells' preference for a particular oxygen level, a biological element set aside in this section and taken up in Sec.~\ref{sec:front}; the plumes are what gravity does to the top-heavy layer that preference leaves behind, and they require nothing biological beyond cells that are heavier than the fluid and swim upward.
\section{Aerotaxis toward a preferred oxygen level drives front formation and climbing}\label{sec:front}

The upward-swimming model of Sec.~\ref{sec:plumes} captures two features of the instability at onset: the plume wavelength and how quickly the plumes appear. It does not, however, produce the structure the plumes come from. In both simulation and experiment they are shed from a dense cell front that can form far from the surface and climb through the chamber (Figs.~\ref{fig:time_evol} and~\ref{fig:chemo_all}), whereas upward swimming on its own gives only the exponential layer of Eq.~(\ref{eq:basestate}), which stays pinned against the surface and never moves. Recovering the front requires what the upward-swimming model leaves out: the cells' aerotactic response to oxygen.

That response is a preference for a particular level of oxygen rather than a simple attraction to it (Eq.~(\ref{eq:vswim})), so the cells do not have to swim all the way to the free surface. They gather instead on whichever contour carries their preferred oxygen level, and because the cells consume the oxygen that defines that contour, the contour shifts as the local oxygen is depleted, carrying the front with it. The front can therefore form deep in the chamber and climb toward the free surface. Whether climbing or at rest, the front is a dense layer of cells above lighter fluid, and this top-heavy stratification can drive the instability.

Here we add aerotaxis but switch gravitaxis off ($\alphag=0$) throughout, so that every structure in this section is aerotactic in origin; gravitaxis is restored in Sec.~\ref{sec:funnel}.

\subsection{An anoxic start: the front forms just beneath the surface}

\begin{figure}[!tb]
  \centering
  \includegraphics[width=\columnwidth]{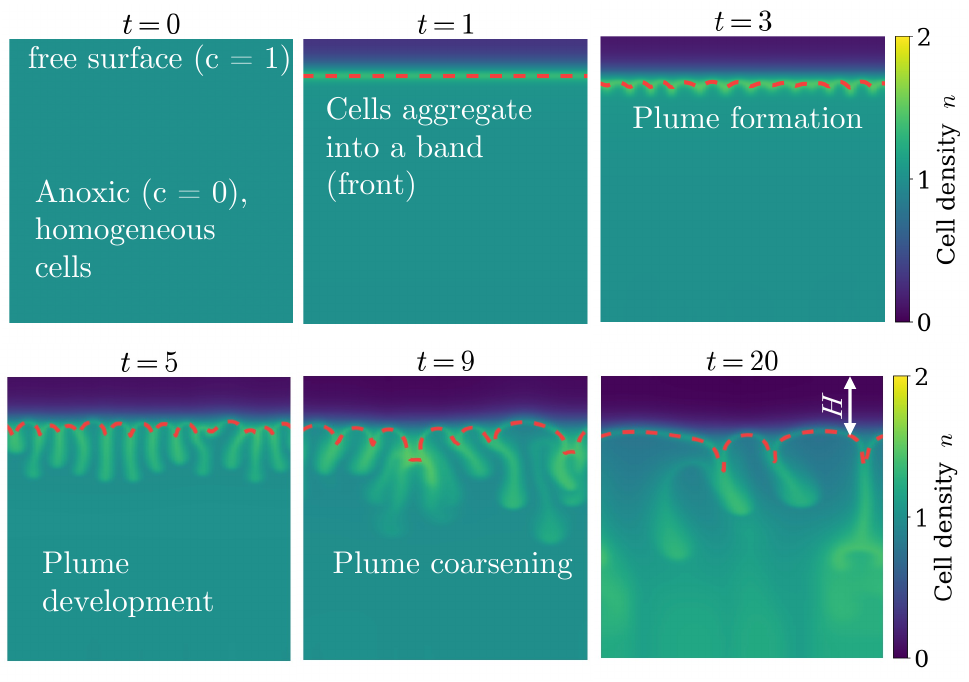}
\caption{\textbf{From an anoxic start, the front forms just below the free surface and sheds plumes.} Simulated cell density $n$ at $t=0,\,1,\,3,\,5,\,9,\,20$ (left to right, top to bottom), for an initial oxygen concentration $c_{\mathrm{init}}=0$ throughout the domain, $\Sh=1$, $\Pecell=50$, $\Peoxy=5000$, $\Lambda=0.1$, $\alphag=0$, $\cstar=0.04$. Oxygen enters only through the free surface, held at the atmospheric value ($c_{\mathrm{top}}=1$). The band first forms pressed against the surface, has separated from it by $t=1$ and settles onto the $c=\cstar$ contour, buckles into descending plumes over $t=3$--$5$, and coarsens into fewer and broader plumes by $t=9$; the pattern reaches a quasi-steady state by $t\approx15$ and is shown here at $t=20$. Red dashed curve: the $c=\cstar$ contour; at $t=0$ oxygen is everywhere below $\cstar$, so no curve is drawn. Movie~S6 shows the whole run, with the oxygen field and the $c=\cstar$ contour. The double arrow in the last frame marks the front--surface gap distance $H$, the same quantity annotated in Fig.~\ref{fig:chemo_all}A. This run and the oxygenated-start run of Fig.~\ref{fig:chemo_all}A share every parameter and differ only in the initial oxygen concentration $c_{\mathrm{init}}$, yet their fronts settle at the same $H$.}
  \label{fig:time_evol}
\end{figure}

We first follow the front in a simulation started from an anoxic medium (initial oxygen concentration $c_\text{init}=0$ throughout the domain), the case closest to the experiments of Sec.~\ref{sec:plumes}, where oxygen enters only by diffusion through the free surface (Fig.~\ref{fig:time_evol}; Movie~S6). As in all simulations, $\Peoxy$ and $\Lambda$ are lowered together so that the front sits at a depth the simulation resolves clearly (Table~\ref{tab:params}; \textit{SI Appendix}, Sec.~2.3). At $t=0$ oxygen is everywhere below $\cstar$, so nothing yet biases the cells. Oxygen then diffuses down from the surface, and the cells climb to meet it, at first gathering into a band pressed directly against the free surface, indistinguishable from ordinary surface accumulation. Only as diffusion carries the oxygen just above the band past $\cstar$ does the band's upper edge get pushed back down the gradient, so that by $t=1$ the band has separated from the surface and settles onto the $c=\cstar$ contour, leaving a thin oxygenated layer between it and the surface. This top-heavy band is gravitationally unstable and sheds descending plumes ($t=3$--$5$) that coarsen as they sink, reaching a quasi-steady state by $t\approx15$.

The front settles where the diffusive supply of oxygen from the surface balances the oxygen consumption rate of the cells, and because the dense cell layer consumes oxygen rapidly, this balance is struck close to the surface: the $\cstar$ contour normally sits just $\sim\!200\,\mu\mathrm{m}$ below the air--water interface, a distance resolved in Fig.~\ref{fig:overview}A and B and drawn much wider in Fig.~\ref{fig:overview}C for clearer visualization. Pinned this close to the top, the front appears to originate at the surface itself, as it did in the anoxic experiments of Sec.~\ref{sec:plumes} (Fig.~\ref{fig:sweeps}). The most direct way to expose the underlying front, and to show that it is a distinct structure rather than mere surface accumulation, is therefore to change the oxygen content of the water.

\subsection{An oxic start: the front climbs from the bottom to the same place}

\begin{figure*}[!tb]
  \centering
  \includegraphics[width=\textwidth]{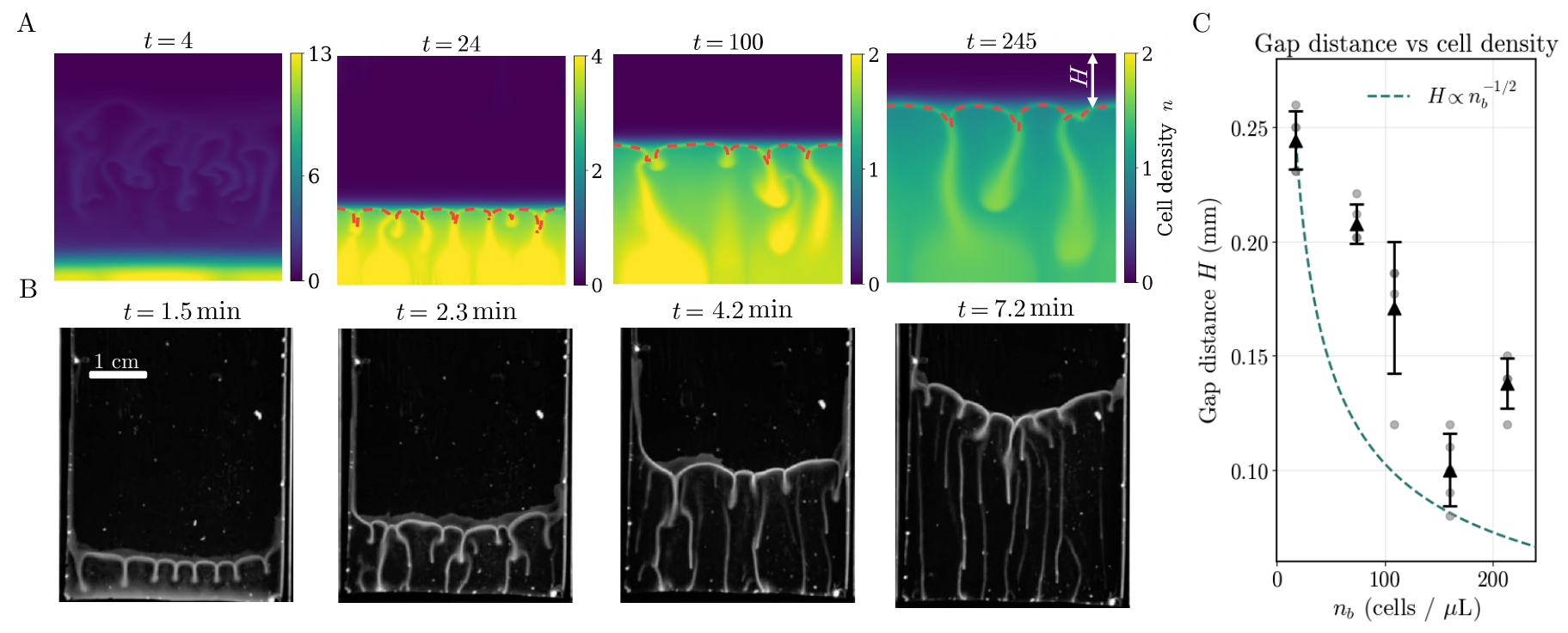}
\caption{\textbf{From an oxic start, the front forms at the bottom and climbs to the same distance below the free surface as from an anoxic start, a distance that falls as the suspension is made denser.} \textbf{(A)} Simulated cell density $n$ at $t=4,\,24,\,100,\,245$ (left to right) from a fully oxic initial condition (initial oxygen concentration $c_{\mathrm{init}}=1$ throughout the domain; $\Sh=1$, $\Pecell=50$, $\Peoxy=5000$, $\Lambda=0.1$, $\alphag=0$; preferred oxygen level $\cstar=0.04$); each panel has its own color scale. The cells first collect at the bottom ($t=4$); a front then forms there, climbs toward the free surface while shedding plumes, and reaches a quasi-steady state by $t=245$. Red dashed curve: the $c=\cstar$ contour, drawn once the front has formed. Double arrow (last frame): the front--surface gap distance $H$ measured in (C). Movie~S7 shows the whole run, with the oxygen field alongside. \textbf{(B)} Dark-field-like images of the corresponding experiment, a \textit{Thiovulum} suspension pre-saturated with oxygen (Movie~S8), at $t=1.5,\,2.3,\,4.2,\,7.2\,\mathrm{min}$ after loading (left to right). Scale bar, $1\,\mathrm{cm}$. \textbf{(C)} Experimentally measured steady-state front--surface gap distance $H$ against the cell number density $n_b$ measured within the front. Gray circles, individual chambers; black triangles, their mean; bars, standard deviation. Dashed curve: $H\propto n_b^{-1/2}$ from Eq.~(\ref{eq:zf}), anchored to the mean at the lowest density.}
  \label{fig:chemo_all}
\end{figure*}

To clearly visualize the front we start instead from a fully oxygenated medium ($c_\text{init}=1\gg\cstar$), in which the front forms at the bottom of the chamber and climbs to its resting depth (Fig.~\ref{fig:chemo_all}). The cells now begin everywhere above their preferred oxygen level. Because oxygen is resupplied only through the surface, the cells' consumption leaves less oxygen farther from the surface, and aerotaxis carries the cells down this gradient, away from the oxygen-rich bulk, collecting at the bottom, the point furthest from the top oxygen source, by $t=4$ (Fig.~\ref{fig:chemo_all}A; Movie~S7). As this layer consumes the surrounding oxygen, an oxic--anoxic front forms near the bottom and climbs steadily toward the surface, sheds Rayleigh--Taylor plumes downward as it goes, and settles into a quasi-steady state by $t=245$. The oxygen field tracks the front directly: it is nearly exhausted beneath the climbing band and stays high above it, so that the front coincides at every time with the $\cstar$ isosurface the cells follow (red dashed curve in Fig.~\ref{fig:chemo_all}A), here swept from the bottom upward rather than pinned near the surface. The experiment on a suspension pre-saturated with oxygen (Fig.~\ref{fig:chemo_all}B; Movie~S8) reproduces the simulated sequence: bottom accumulation, upward front climbing, and downward plume shedding.

From the two oxygen initial conditions, the front settles in the same place: the anoxic quasi-steady state at $t\approx15$--$20$ (Fig.~\ref{fig:time_evol}) and the oxic one at $t=245$ (Fig.~\ref{fig:chemo_all}A) share the same front--surface gap distance $H$, marked in the last frame of each, and the same fully developed plume pattern. They differ greatly, however, in how long they take to get there: the anoxic front only has to retreat a short distance from the surface, while the oxic front climbs the full height of the chamber. The initial oxygen level determines only the route the front takes, not where it finally comes to rest.

\subsection{The front's distance from the surface falls as the suspension is made denser}

The front's resting position follows from the two-layer structure beneath the free surface (Fig.~\ref{fig:overview}C): a cell-free gap of thickness $H$, through which oxygen diffuses down from the surface without being consumed, and below it the band itself, of thickness $\delta$, which consumes it; beneath the band the fluid is anoxic. Because the cell-free gap consumes no oxygen, the oxygen profile across it is linear and carries a constant diffusive flux of oxygen into the band; at steady state the band consumes oxygen at exactly this rate, and its lower edge lies where the oxygen runs out. Solving the steady-state oxygen diffusion equation in each layer and matching the oxygen flux leaving the gap to the rate the band consumes it (\textit{SI Appendix}, Sec.~2.2) gives the gap thickness
\begin{equation}\label{eq:zf}
  H = \sqrt{\frac{D_\text{oxy}}{2\,\lambda_\text{dim}\,n_b}}\,
      \frac{1-\cstar}{\cstar},
\end{equation}
with $n_b$ the cell density within the band and $\lambda_\text{dim}$ the per-cell oxygen uptake coefficient. The front therefore sits closer to the surface the more oxygen the band consumes per unit volume. Measuring $H$ against the cell density within the front bears this out (Fig.~\ref{fig:chemo_all}C): the gap falls from $\sim\!0.25$ to $\sim\!0.10\,\mathrm{mm}$ as $n_b$ rises over a roughly tenfold range, though at intermediate densities it lies above the $n_b^{-1/2}$ scaling of Eq.~(\ref{eq:zf}) (dashed curve), and the densest front breaks the trend at $\sim\!0.14\,\mathrm{mm}$. We do not resolve that discrepancy here. Measuring $n_b$ is itself imprecise: the front is thin, so a pipette sample drawn from it also takes up some of the cell-poor fluid around it, diluting the sample by an amount that varies from one measurement to the next.

However, the aerotactic response has a limit. The aerotactic speed carries the factor $h_\nabla$, which vanishes wherever the oxygen gradient does, and beneath the front the cells have consumed the oxygen almost completely, leaving both $c$ and $\bnabla c$ near zero. Cells that the plumes carry into this anoxic interior therefore have almost no aerotactic means of swimming back, and return to the front only passively, with the upwelling flow between the plumes and by diffusion. Gravitaxis is the only term in Eq.~(\ref{eq:vswim}) that drives cells upward without reference to the oxygen field. It is therefore the only way for cells that find themselves well below the front to swim back. Section~\ref{sec:funnel} shows that gravitaxis, acting together with the cells' preference for a particular oxygen level, can also turn oxygen-poor plumes into oxygen-rich funnels.

\section{Gravitaxis converts oxygen-poor plumes into oxygen-rich funnels}\label{sec:funnel}

\begin{figure*}[!tb]
  \centering
  \includegraphics[width=0.55\textwidth]{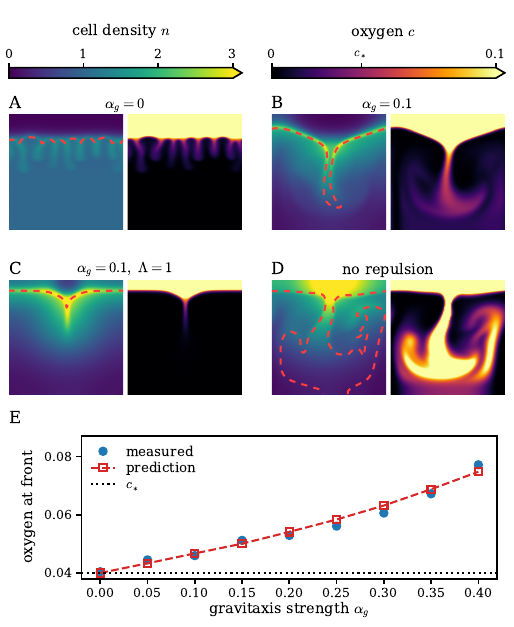}
\caption{\textbf{With gravitaxis, the descending plumes become funnels, whose cores are cell-free and oxygen-rich.} \textbf{(A--D)} Four variants of the model ($\Sh=2$, $\Pecell=50$, $\Peoxy=5000$, $\cstar=0.04$ throughout), each started from an anoxic medium ($c_\mathrm{init}=0$) and shown at the same time, $t=15$.
Each pair shows the simulated cell density $n$ (left) and oxygen concentration $c$ (right);
the color bars at the top apply to all four pairs.
Oxygen is shown on a linear scale from $0$ to $0.1$,
and higher values, near the free surface, are shown in the color for $0.1$.
Red dashed curve on the cell-density panels: the $c=\cstar$ contour, the cells' preferred oxygen level. \textbf{(A)} Aerotaxis only, $\alphag=0$: the front sheds short, cell-rich plumes, and the $\cstar$ contour stays on the front rather than following them down, so the plumes are oxygen-poor and the water below the front stays dark in the oxygen panel. \textbf{(B)} Gravitaxis added ($\alphag=0.1$): the front now sits above the $\cstar$ contour, so the water sinking from it carries oxygen above $\cstar$. The front and the $\cstar$ contour are too close to tell apart here, since oxygen rises steeply across the front; (E) measures the offset between them. The cells leave the sinking oxygen-rich water and collect along its edges, forming two thin sheets that flank a cell-free core: a \emph{funnel}, whose arms the $\cstar$ contour traces. The oxygen panel shows the oxygen-rich core running down between the sheets. \textbf{(C)} A run identical to (B) except for the consumption rate, raised tenfold from $\Lambda=0.1$ to $\Lambda=1$: the core narrows, the oxygen in it is used up a short distance below the front, the $\cstar$ contour closes there, and below it the structure is again a cell-rich plume. \textbf{(D)} A run identical to (B) except that the repulsive branch of aerotaxis is removed ($h_C$ truncated to zero for $c>\cstar$), so that cells no longer swim away from oxygen above $\cstar$: the sinking water still carries that oxygen down, and far more of it than in (B), but the cells now sink with it and no funnel forms. Movie~S9 shows the four runs from $t=0$ to $15$. \textbf{(E)} Oxygen concentration at the front (the peak of the steady-state cell density profile) against the gravitaxis strength $\alphag$. Fluid advection is switched off in these runs, so the front settles without shedding plumes or funnels and its oxygen level can be read directly. Blue circles: measured concentration. Red squares: the resting level $C_\text{front}$ predicted by Eq.~(\ref{eq:Ceq}). Dotted line: the preferred level $\cstar=0.04$. The front rests at $\cstar$ when $\alphag=0$ and climbs to roughly $2\cstar$ at $\alphag=0.4$.}
  \label{fig:funnel_types}
\end{figure*}

\subsection{Gravitaxis lifts the front above \texorpdfstring{$\cstar$}{c*} and hollows out the plumes}

In Sec.~\ref{sec:front} the $\cstar$ contour sits exactly on the front (Movie~S6; Fig.~\ref{fig:chemo_all}A, $t=245$) and does not extend into the plumes the front sheds (Fig.~\ref{fig:funnel_types}A; Movie~S9). These plumes are therefore oxygen-poor: below the front the water is almost free of oxygen (Fig.~\ref{fig:funnel_types}A, right). They are also cell-rich, because the \emph{downwelling}, the column of water that a gravitational instability sends down, sinks under the weight of the cells, and nothing here drives the cells out of its core.

Adding gravitaxis changes this (Fig.~\ref{fig:funnel_types}B). Gravitaxis causes cells to swim upwards regardless of the oxygen gradient. Aerotaxis vanishes at $\cstar$ ($h_C=0$), so there gravitaxis alone acts and carries the cells up into oxygen-richer water. Where the oxygen concentration exceeds $\cstar$, aerotaxis sends cells down the oxygen gradient; near the front that gradient points up toward the free surface, so aerotaxis acts downward, against gravitaxis, and grows stronger the further oxygen exceeds $\cstar$. The front settles where the two balance, at an oxygen level somewhat higher than $\cstar$. The cells sinking from this front therefore carry down water whose oxygen concentration exceeds $\cstar$. Inside this downwelling, oxygen is highest in the core and falls off toward the sides, so aerotaxis now sends cells sideways, out of the core to its edges, where the oxygen concentration has fallen back to $\cstar$. The result is two thin, cell-rich sheets riding the $\cstar$ contour (Fig.~\ref{fig:funnel_types}B, left) on either side of a cell-free, oxygen-rich core: a \emph{funnel}, rather than a plume. The oxygen field shows the core directly: oxygen above $\cstar$ runs down between the two sheets, well below the front (Fig.~\ref{fig:funnel_types}B, right).

If gravitaxis is what lifts the front above $\cstar$, the oxygen level at the front should follow from the gravitaxis--aerotaxis balance alone. We test it by comparing the oxygen level the balance predicts at the front with the level the simulations produce there, over a range of gravitaxis strengths ($\alphag>0$), with advection switched off so that the front's steady state can be read without the structures it would otherwise shed disturbing it. At steady state the front comes to rest where the vertical gravitactic and aerotactic contributions to Eq.~(\ref{eq:vswim}) cancel, which gives the oxygen concentration there, $C_\text{front}$,
\begin{equation}\label{eq:Ceq}
  \alphag = h_\nabla|_\text{front}\,\frac{C_\text{front}-\cstar}{C_\text{front}}
  \quad\Longrightarrow\quad
  C_\text{front} = \cstar\,\frac{h_\nabla|_\text{front}}{h_\nabla|_\text{front}-\alphag},
\end{equation}
where $h_\nabla|_\text{front}$ is $h_\nabla$ evaluated at the front, so that $C_\text{front}\to\cstar$ as $\alphag\to0$ and $C_\text{front}$ rises above $\cstar$ as gravitaxis strengthens. The measured concentration follows this curve closely across the swept range of $\alphag$ (Fig.~\ref{fig:funnel_types}E), so gravitaxis alone causes the excess $C_\text{front}-\cstar$ that the sinking water carries into the funnel.

The width of the funnel's core depends on how fast the cells consume the oxygen in excess of $\cstar$ that the front sends down. Fig.~\ref{fig:funnel_types}C repeats panel B with every parameter unchanged except the consumption rate $\Lambda$, which is raised tenfold; the core narrows, the $\cstar$ contour closes at a shallow depth, and below it the structure reverts to an ordinary cell-rich plume. The same structures appear in our experiments. Viewed at higher magnification, many of the plumes of the height scan (Fig.~\ref{fig:sweeps}B) and of the gap-width scan (Fig.~\ref{fig:sweeps}C; Movie~S4) have a hollow core. This core either closes a short distance below the front, as in Fig.~\ref{fig:funnel_types}C, or stays open, as in Fig.~\ref{fig:funnel_types}B.
In the model, a funnel and a plume are two regimes of the same instability. The sinking water carries down oxygen above $\cstar$, and the cells at its edges consume this excess along the way. The core is cell-free only down to the depth where its oxygen has fallen back to $\cstar$. This depth becomes shallower as the suspension is made denser, since $\Lambda\propto n_0$ (Table~\ref{tab:params}); the same dependence draws the front toward the surface in Sec.~\ref{sec:front} (Fig.~\ref{fig:chemo_all}C). In a simulation of a suspension diluted fourfold, which raises $\Sh$ as it lowers $\Lambda$, the funnel is wider (\textit{SI Appendix}, Fig.~S3). What controls the form of the descending structures in our experiments is less clear, and we return to it in the Discussion.

Our explanation of the funnel's hollow core rests on the repulsive branch of $h_C(c)$ (Fig.~\ref{fig:overview}D), which drives cells away from oxygen above $\cstar$ and pushes them off the oxygen-rich water sinking from the front. Numerically switching the repulsive branch of aerotaxis off, so that cells still swim up the oxygen gradient where oxygen is below $\cstar$ but no longer swim away where it is above $\cstar$, fills the core in. The downwelling still carries oxygen-rich water down, more of it than in the funnel (Fig.~\ref{fig:funnel_types}D, right), but the cells now sink with it instead of leaving it, and no funnel forms (Fig.~\ref{fig:funnel_types}D, left). The funnel's hollow core is thus a signature of the cells' microaerophilic response.

\begin{figure}[!tb]
  \centering
  \includegraphics[width=\columnwidth]{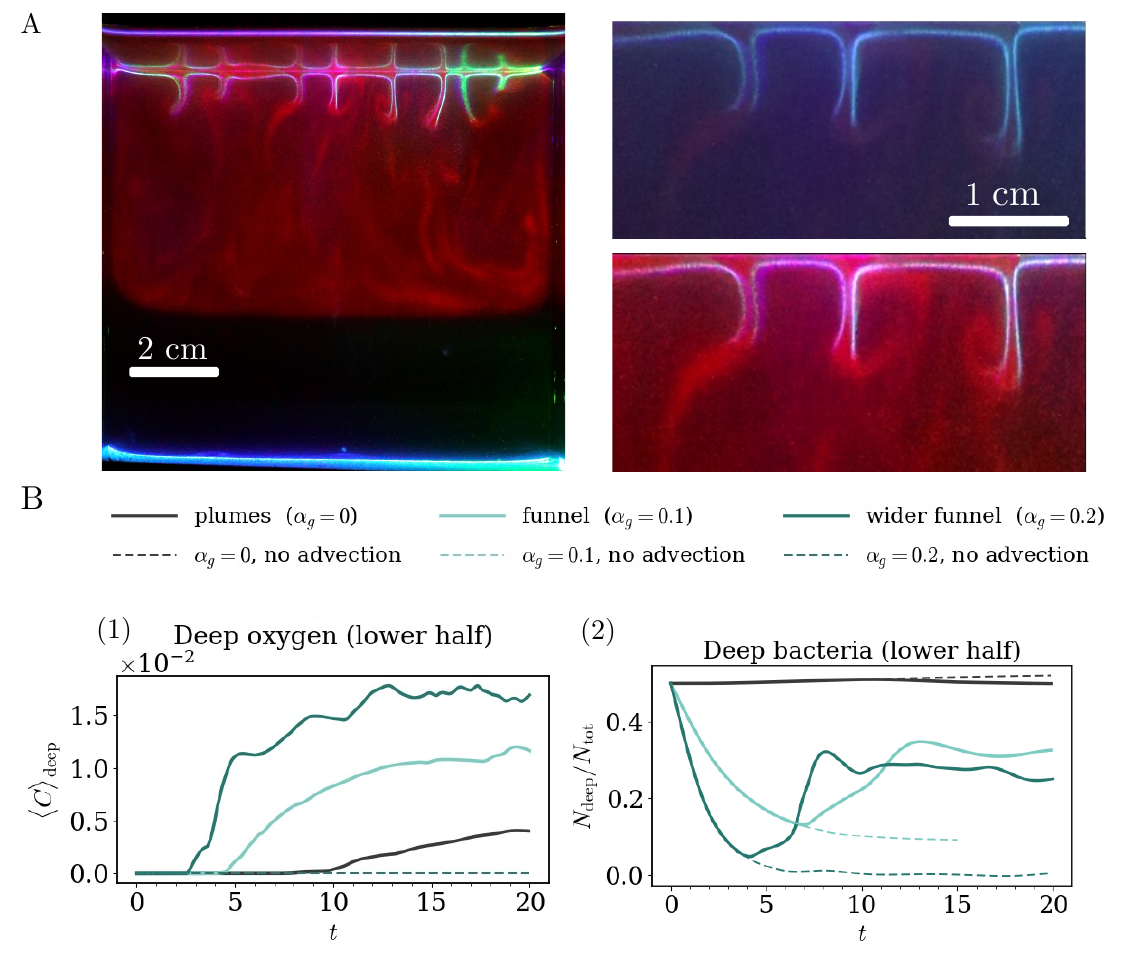}
\caption{\textbf{The funnel carries oxygen and cells down into the anoxic water, which diffusion alone does not reach.} \textbf{(A)} A laser-sheet section through a culture grown over sulfidic agar in a glass aquarium (Methods), with resazurin, an oxygen-sensitive dye that appears pink where oxygen is present; the cells scatter the laser light and appear blue-green. \emph{Left:} the full section. From top to bottom, the section shows pink water that contains oxygen, a dark layer of oxygen-poor water that contains sulfide diffusing up from the agar, and the sulfidic agar, seen as the bright blue line at the bottom. Scale bar, $2\,\mathrm{cm}$. \emph{Right:} a close-up of the descending structures in the same section, as recorded (top) and enhanced (bottom); scale bar, $1\,\mathrm{cm}$. The cell sheets flank a pink, oxygen-rich core, the hollow funnel predicted in Fig.~\ref{fig:funnel_types}B, and pink filaments trail below the funnels. The left and bottom-right images were enhanced to improve visualization of the dye and the cells: brightness, contrast, and color saturation were adjusted identically for both images and uniformly across each entire image. The dye signal alone, with the cells' contribution to the red channel removed, is shown in \textit{SI Appendix}, Fig.~S5. \textbf{(B)} Simulations at $\Sh=1$, $\Pecell=50$, $\Peoxy=5000$, $\Lambda=0.1$, $\cstar=0.04$, started from an anoxic medium as in Fig.~\ref{fig:funnel_types}, for three gravitaxis strengths, $\alphag=0$ (plumes), $0.1$ (funnels) and $0.2$ (wider funnels), each with fluid advection on (solid) and off (dashed) and followed over the course of the run. The no-advection runs retain the same swimming and consumption but suppress the instability, so that the front forms without shedding plumes or funnels. \textbf{(1)} Mean oxygen in the lower half of the chamber against time. Without advection it stays at zero. With advection it rises; stronger gravitaxis makes it rise sooner and reach a higher level. \textbf{(2)} Fraction of cells in the lower half against time. At $\alphag=0$ it hardly changes, with or without advection. At $\alphag>0$ it drops as gravitaxis lifts the cells: without advection it drops to zero, while with advection it drops and then recovers to between a quarter and a third of the population.}

\label{fig:funnel_transport}
\end{figure}

\subsection{The funnel carries cells and oxygen back into the anoxic interior}

Cells leave the core of a funnel because the water there holds oxygen above $\cstar$ (Fig.~\ref{fig:funnel_types}B), so wherever a funnel forms its core should be oxygen-rich. To visualize the oxygen, we imaged a culture grown in a glass aquarium over sulfidic agar, with resazurin, an oxygen-sensitive dye, added to the medium (Methods). Two laser sheets, at 450 and 532 nm, were swept through the aquarium, so that each video frame records a planar section through the culture; the cells scatter the laser light and appear blue-green, while the dye appears pink where oxygen is present. The cells mark the front just below the free surface and, hanging from it, a row of funnels, each made of two thin cell sheets with a pink, oxygen-rich core between them (Fig.~\ref{fig:funnel_transport}A, left, with a close-up at right). The oxygen-rich water does not stop where the cell sheets do, as faint pink clouds trail from the tip of each funnel down into the oxygen-poor water beneath it. Oxygen reaches only partway down the aquarium, ending in a sharp horizontal boundary, below which lies oxygen-poor water that contains sulfide diffusing up from the agar (Discussion). Removing the cells' contribution to the red channel, which leaves the dye alone, confirms that the pink regions mark oxygen rather than light scattered by the cells: within the oxygenated region the dye signal is brightest along filaments trailing downward from the base of each funnel (\textit{SI Appendix}, Sec.~4 and Fig.~S5).

To follow how much oxygen reaches the lower half of the chamber over the course of a run, and how many cells go with it, we turn to the simulations. We simulate the model at three gravitaxis strengths: $\alphag=0$, which sheds plumes, and $\alphag=0.1$ and $0.2$, which shed funnels of increasing width, since stronger gravitaxis lifts $C_\text{front}$ further above $\cstar$ and pushes the $\cstar$ contour further out on either side of the core (\textit{SI Appendix}, Fig.~S4). To compare with a chamber in which everything else is the same but no plumes or funnels form, we repeat each run with advection switched off. In this control, the cells still swim and consume oxygen and the front still forms, but it never goes unstable.

No oxygen ever reaches the lower half of the chamber in the controls, at any gravitaxis strength (Fig.~\ref{fig:funnel_transport}B1, dashed): diffusion alone does not carry oxygen past the front. With advection on, the plumes and funnels carry oxygen into the lower half, and the stronger the gravitaxis the earlier it starts to build up there and the more of it accumulates, since a wider funnel carries more oxygen down in its core (Fig.~\ref{fig:funnel_transport}B1, solid). The cells tell a more complicated story (Fig.~\ref{fig:funnel_transport}B2). At $\alphag=0$ their number in the lower half barely moves, with or without the plumes: the water there carries no oxygen and no oxygen gradient, so there is nothing for aerotaxis to act on and those cells stay where they are. At $\alphag>0$ the cells leave the lower half, since gravitaxis carries them upward regardless of the oxygen around them; in the control they leave it altogether. With the funnels forming, the cells drain upward exactly as in the control for as long as the front stays intact. The two curves separate at the moment the front has gathered enough cells to go unstable and starts shedding funnels; from there the funnels carry cells back down, and the number in the lower half stops falling and climbs back to between a quarter and a third of the population by the end of the run. Gravitaxis and the funnels it induces thus carry cells in opposite directions. Gravitaxis lifts them out of the anoxic lower half, and the funnels deliver them back into it, along with the oxygen that diffusion alone does not carry past the front.

\section{Discussion}\label{sec:discussion}

Research on bioconvection has a long history, and a separate theory has been developed for each tactic response of the cells.
Classical theories of the bioconvective instability need many dimensionless parameters: the gyrotactic theory has a Rayleigh number, a Schmidt number, a layer-depth parameter, a gyrotaxis number, and a cell-ellipticity parameter~\cite{hill1989growth}, and the aerotactic theory a Rayleigh number and three further independent parameters, for oxygen consumption, directed swimming, and the ratio of oxygen to cell diffusivity~\cite{hillesdon1996bioconvection}. The large number of coupled parameters obscures the mechanism of plume formation. That mechanism is the same as in Rayleigh--B\'enard convection, the classic case in which fluid heated from below rises and cold fluid sinks: a dense layer above lighter fluid sheds plumes. Active swimming is not even needed: evaporation concentrates salt at the surface of salty water, and the resulting dense layer sheds plumes closely resembling those of aerotactic bioconvection, whether the water carries non-motile bacteria or inert microspheres~\cite{Dunstan2018}. The model of Sec.~\ref{sec:plumes} reduces the cells' various tactic responses to upward swimming at the onset of the bioconvective instability. With only two parameters, $\Sh$ and $\Pecell$, it still predicts how the plume wavelength changes across the density, height, and gap-width sweeps. It predicts these trends rather than the wavelength itself, since $\Sh$ and $\Pecell$, and with them the predicted wavelength, are known only to within an order-one factor.

The model predicts the onset rate only qualitatively (\textit{SI Appendix}, Fig.~S2). Part of the reason is that the experimentally measured onset rate is the inverse of the time the plumes take to form, which includes building the top-heavy layer from a relatively homogeneous suspension and the plumes' nonlinear growth, so it is orders of magnitude slower than the linear growth rate $\sigma_{\max}$ predicted by the stability analysis. Gyrotaxis, which the model omits, could speed up onset by focusing cells into the plumes~\cite{kessler1985hydrodynamic,pedley1988growth}; whether it affects the plume wavelength has not been tested.

Tilting the Hele-Shaw chamber in Sec.~\ref{sec:plumes} weakens the effective buoyancy by a factor $\cos\phi$ (Eq.~(\ref{eq:Stilt})), as in an inclined porous-medium layer~\cite{bories1973,caltagirone1985,rees2011}, and this weakening should only lengthen the wavelength; the wavelength measured at $30^\circ$ and $45^\circ$, shorter than in the vertical chamber, thus needs another mechanism. Tilt acts in two further ways that Eq.~(\ref{eq:Stilt}) leaves out. First, tilt lowers the cells' upward swimming speed in the plane of the chamber, which the stability analysis holds fixed at unity (Eq.~(\ref{eq:vswim_grav})). The cells swim upward by both gravitaxis and aerotaxis, and tilt reduces only the in-plane component of gravitaxis; because the relative contributions of the two are unknown, the decrease in swimming speed is unknown as well. Second, gravity has a component, $g\sin\phi$, across the Hele-Shaw gap. Such a component drives the Boycott effect, which greatly accelerates the sedimentation of suspended heavy particles~\cite{boycott1920,acrivos1979,herbolzheimer1981}. Because a Boycott flow across the gap would depend on the gap width, repeating the tilt sweep at a second gap width would show whether the Boycott effect is at work. Both effects lower $\Sh$, opposite to Eq.~(\ref{eq:Stilt}), and so could account for the shorter wavelength at intermediate tilt angles.

Section~\ref{sec:funnel} predicts that the higher the oxygen consumption rate, the sooner a funnel closes into a plume. Depending on the experiment, we observe funnels that stay open throughout their length (Fig.~\ref{fig:funnel_transport}A), funnels that close into plumes a short distance below the front (Fig.~\ref{fig:sweeps}B), open and closing funnels in one chamber (Fig.~\ref{fig:sweeps}C, bottom), and frequently no funnels at all, only plumes. The scan of the Hele-Shaw gap width $b$ alone shows all of these forms (Movie~S4): the funnels close a short distance below the front at $b=0.127\,\mathrm{mm}$, only plumes form, with no apparent funnels, at $b=1.5\,\mathrm{mm}$, and the funnels remain open at $b=3\,\mathrm{mm}$. These chambers hold the same suspension, so widening the gap leaves the oxygen consumption rate unchanged; what it raises is the sedimentation speed $V_\text{sed}\propto n_0 b^2$, the speed at which the cell-laden water sinks. The faster the water sinks, the farther it should carry oxygen below the front before the cells consume it, and the longer the funnel should stay open. Raising the cell density, by contrast, raises both the consumption rate and the sedimentation speed, and in our experiments it has no visible effect: every chamber of the density scan shows only plumes (Fig.~\ref{fig:sweeps}A). These observations do not establish what controls the form of the funnel. A first step toward that would be to image one culture over a dilution series and over a range of gap widths, with resazurin marking how far oxygen reaches below the front.

The functional form of the swimming law in Eq.~(\ref{eq:vswim}) was chosen for its qualitative behavior, not derived from measurements of how the cells respond to oxygen. Any other form of $h_C$ that steers cells toward $\cstar$ from both higher and lower oxygen levels would be expected to produce qualitatively the same front and funnels, since the funnel depends on this microaerophilic response (Fig.~\ref{fig:funnel_types}D). In future work, with cell and oxygen fields measured together over time, data-driven methods that infer governing equations from such fields~\cite{brunton2016sindy,rudy2017pdefind} could recover the whole swimming law of Eq.~(\ref{eq:vswim}). A realistic swimming law would turn the qualitative agreement of Secs.~\ref{sec:front} and~\ref{sec:funnel} into a quantitative one.

Our model tracks oxygen but not sulfide, which suffices because \textit{Thiovulum} steers by oxygen
instead of by the sulfide concentration~\cite{fenchel1994motility,thar2001true}.
In nature these cells swim above sulfidic sediment,
with oxygen supplied from the water above and sulfide diffusing up from below,
so the cells' upward swimming and the funnels' downward transport of cells and oxygen are what would keep both halves of their metabolism supplied;
in comparison, in the veil that \textit{T.~majus} builds just above sulfidic sediment,
the cells stay anchored and rotate their flagella to pull oxygenated water to themselves~\cite{fenchel1998veil}.
The funnels' downward transport of oxygen would also change the cells' living environment.
In \textit{Thiovulum} veils and \textit{Beggiatoa} mats,
oxygen from above and sulfide from below overlap only in a layer about $50\,\mu\mathrm{m}$ thick,
where both persist for less than a second and the sulfide is oxidized by the bacteria~\cite{jorgensen1983colorless}.
How far oxygen permeates the water against the sulfide rising from below therefore decides where this layer lies (Fig.~\ref{fig:funnel_transport}A).
In marine sediments, sulfide oxidation accounts for a considerable part of the seabed's oxygen uptake~\cite{jorgensen2019sulfur},
and sulfide that escapes into the bottom water is highly toxic to marine life~\cite{seitaj2015cable}.
Provided natural populations are dense enough for their front to become unstable,
the funnels, which carry oxygen below the front (Fig.~\ref{fig:funnel_transport}B1),
could push the oxygen--sulfide boundary down toward the sediment and limit the sulfide that escapes into the water above, which matters most in shallow coastal waters such as salt marshes and lagoons.
Bioconvection also acts at the scale of lakes: in meromictic Lake Cadagno, the purple sulfur bacterium \textit{Chromatium okenii} mixes layers $0.3$ to $1.2\,\mathrm{m}$ thick~\cite{Sommer2017}.
Similar structures may therefore shape oxygen--sulfide interfaces in stratified lakes as well, and in the sulfidic caves where \textit{Thiovulum} also lives~\cite{bizic2023cave}.

\section{Methods}\label{sec:methods}

\subsection{Simulations} We integrate Eqs.~(\ref{eq:velocity})--(\ref{eq:vswim}) with the Dedalus~v3 pseudo-spectral framework~\cite{Burns2020} in the dimensionless domain $[0,L_x]\times[0,L_z]$ with $L_x=L_z=1$ (numerical implementation in \textit{SI Appendix}, Sec.~2.3). The horizontal periodicity does not impose side walls, so $L_x$ sets only the horizontal period, and the domain represents a laterally extended layer rather than a fixed aspect ratio chamber. The free surface at the top and the wall at the bottom are impermeable to fluid and cells. Oxygen is supplied only from the top surface, held at the atmospheric saturation value, while the bottom wall is sealed to oxygen. Every run begins from a spatially uniform cell field $n=1$ perturbed by small ($10^{-3}$) random noise to seed the instability, whereas the linear stability analysis is instead carried out about the exponential base-state profile of Eq.~(\ref{eq:basestate}). Unless stated otherwise we take $\Sh=1$, $\Pecell=50$, $\Peoxy=5000$, $\Lambda=0.1$, $\alphag=0$, $\cstar=0.04$, and $\alphanab=1$.

These values are chosen to represent the experiment, not fitted to it: the measured swimming speed, gap, chamber height, buoyant excess, and oxygen diffusivity set $\Pecell$ and $\Sh$ to within an order-one factor of the values used here, while $\Peoxy$ and $\Lambda$ are lowered together so that the front, which physically sits closer to the surface than our grid resolves, falls at a resolvable depth without altering the diffusion--consumption balance that governs its position. The estimates are given in \textit{SI Appendix}, Sec.~2.3.

\subsection{Cultures} Experiments used \textit{Candidatus} Thiovulum citatum strain ST-3~\cite{schaible2026fastest}, enriched from sulfidic marine sediment of the University of California, Santa Barbara campus lagoon. Cells were maintained in artificial seawater medium over a sulfide-amended agarose layer, where opposing gradients of oxygen and sulfide reproduce the oxic--anoxic interface the cells occupy in nature. The enrichment is non-axenic, containing six co-occurring bacterial species, and has been maintained for nearly two years.

\subsection{Hele-Shaw experiments} Suspensions were imaged in vertical Hele-Shaw chambers of two sizes, both quasi-two-dimensional. The density, height, gap-width, and tilt scans of Fig.~\ref{fig:sweeps} used chambers of lateral width $L_x=7.6\,\mathrm{cm}$ and height $5.1\,\mathrm{cm}$ (3 by 2 inches); the gap was $b=3\,\mathrm{mm}$ in the density, height, and tilt scans and was varied from $0.127$ to $6.0\,\mathrm{mm}$ in the gap-width scan.
The oxic-start experiment of Fig.~\ref{fig:chemo_all}B used a taller, narrower chamber of gap width $b=2\,\mathrm{mm}$, lateral width $L_x=3.8\,\mathrm{cm}$, and height $L_z=7.6\,\mathrm{cm}$ (1.5 by 3 inches), with aspect ratio $L_z/b\approx 38$. Two oxygen initial conditions were prepared to mirror the simulations: an anoxic start using deoxygenated water, and a fully oxic start in which the suspension was saturated by pumping oxygen into it before loading. Unlike in Ref.~\cite{johnson2026pattern}, no reducing agent was added in any experiment reported here. In both cases the cells were seeded as uniformly as possible across the chamber.
Bioconvection was recorded as a dark-field-like timelapse,
using the imaging setup described in Ref.~\cite{johnson2026pattern},
at one frame per second except in the fully oxic case of Fig.~\ref{fig:chemo_all}B,
which was recorded at one frame every $0.29\,\mathrm{s}$.
The cell density within the front, $n_b$ (Fig.~\ref{fig:chemo_all}C), was measured by withdrawing $90\,\mu\mathrm{L}$ of the front with a pipette and fixing the cells with paraformaldehyde ($1\%$ final concentration). A $10\,\mu\mathrm{L}$ aliquot was loaded into an improved Neubauer hemocytometer (Millicell, Millipore) and the cells in six $1\times1\,\mathrm{mm}$ squares were counted under a $10\times$ objective; each sample was counted three times, and the density was corrected for the dilution by the fixative.

\subsection{Light-sheet imaging} The images of Fig.~\ref{fig:funnel_transport}A were taken from a culture grown in a glass aquarium ($110\times130\times150\,\mathrm{mm}$) containing $1\%$ (w/v) agarose made with $20\,\mathrm{mM}$ sodium sulfide, overlaid with seawater medium supplemented with $1\,\mu\mathrm{M}$ resazurin. In a darkened room, $450$ and $532\,\mathrm{nm}$ laser sheets on a motorized stage, as in the light-sheet setup of Ref.~\cite{schaible2026fastest}, were swept $150\,\mathrm{mm}$ through the aquarium at $6\,\mathrm{mm\,s^{-1}}$ while a camera recorded 4K video at 24 frames per second, so that successive frames are sections $0.25\,\mathrm{mm}$ apart.

\section*{Data availability}
The timelapse recordings from which the frames in Fig.~\ref{fig:sweeps} were taken are provided as Movies~S2--S5, the recording from which the frames in Fig.~\ref{fig:chemo_all}B were taken as Movie~S8, and the open-beaker recording as Movie~S1. The simulations of Figs.~\ref{fig:time_evol}, \ref{fig:chemo_all}A and \ref{fig:funnel_types}A--D are shown as Movies~S6, S7 and S9. The simulation code is archived at Zenodo (DOI: \href{https://doi.org/10.5281/zenodo.25027842}{10.5281/zenodo.25027842}).


\begin{acknowledgments}
The authors declare no competing interests.
\end{acknowledgments}

\bibliography{references}

\end{document}


\maketitle

\noindent\textbf{This Supplementary Information includes:}
\begin{itemize}
  \item Supplementary text
  \begin{itemize}
    \item Sec.~\ref{si:derivation}: Derivation of the governing equations
    \item Sec.~\ref{si:estimation}: Parameter estimation
    \item Sec.~\ref{si:lsa}: Linear stability analysis
    \item Sec.~\ref{si:unmix}: Isolating the oxygen-indicator signal from cell scattering
  \end{itemize}
  \item Legends for Movies S1 to S9 (Sec.~\ref{si:movies})
  \item Figs.~S1 to S5
  \item Table~S1
\end{itemize}

\noindent\textbf{Other supplementary materials for this manuscript include:}
\begin{itemize}
  \item Movies S1 to S9
\end{itemize}

\clearpage

\section{Derivation of the governing equations}\label{si:derivation}

This section derives the governing equations of the main text. The flow equation, Eq.~(1), follows from the Navier--Stokes equations averaged across the Hele-Shaw gap. The cell equation, Eq.~(2), accounts for how cells spread by random swimming, swim in a preferred direction, and are carried by the flow; the oxygen equation, Eq.~(3), accounts for how oxygen diffuses, is carried by the flow, and is consumed by the cells. The swimming velocity, Eq.~(4), is a qualitative model of the cells' microaerophilic response to oxygen, together with their upward swimming. Non-dimensionalizing the equations then defines $\Sh$, $\Pecell$, $\Peoxy$, $\Lambda$, and $\alphag$. Table~\ref{tab:si-scales} lists the characteristic scales; the dimensionless parameters are listed in Table~I of the main text.

\subsection{Momentum equation: Stokes (Hele-Shaw) reduction}\label{si:momentum}

The suspension fills a Hele-Shaw chamber: two parallel plates a gap width $b$ apart, with $y$ normal to the plates and the flow in the $(x,z)$ plane, whose in-plane dimensions, of order $L$, are much larger than $b$. The cells are denser than water, so a suspension of $n$ cells per unit volume, each of volume $V_\text{cell}$ and excess density $\Delta\rho$, carries an extra body force $\bm{f}=\Delta\rho\,n\,V_\text{cell}\,\bm{g}$. At the low Reynolds numbers of the chamber inertia is negligible, and the Navier--Stokes momentum equation with the buoyancy force $\bm{f}$ reduces to Stokes flow, $\bnabla p=\mu\bnabla^2\bu+\bm{f}$, with $p$ the pressure in excess of hydrostatic. Because $b\ll L$, the velocity varies much faster across the gap than along the plates, $\p_y\sim1/b\gg\p_x,\p_z\sim1/L$, and the viscous term reduces to $\mu\,\p_{yy}\bu$. Incompressibility then keeps the velocity across the gap small, $u_y\sim Ub/L\ll U$, so that $\p_y p\sim\mu U/(bL)\ll\p_x p$ and the pressure is uniform across the gap to leading order, $p=p(x,z,t)$. Integrating $\mu\,\p_{yy}\bu=\bnabla p-\bm{f}$ twice in $y$, with no slip on the plates at $y=0$ and $y=b$, gives the parabolic profile $\mu\bu=(\bnabla p-\bm{f})(y^2/2-by/2)$. Averaging the velocity across the gap gives the Hele-Shaw (Darcy) relation
\begin{equation}\label{eq:si-hs}
    \boxed{\;\bu = -\frac{b^2}{12\mu}\left(\bnabla p - \bm{f}\right)\;}
\end{equation}
in which, here and in the main text, $\bu$ denotes the gap-averaged in-plane velocity.

\subsection{Cell continuity equation}\label{si:cell}

We neglect cell division and death over the duration of an experiment, so the cell density changes only through the cell flux $\bJ$, $\p_t n+\bnabla\cdot\bJ=0$. The flux has three parts: random swimming, which spreads cells down their own concentration gradient, $-D_\text{cell}\bnabla n$; transport by the flow, $n\bu$; and directed swimming, $n\vswim$. Substituting the three parts gives
\begin{equation}
    \p_t n = D_\text{cell}\bnabla^2 n
        - \bnabla\cdot\!\left[n\left(\bu+\vswim\right)\right],
\end{equation}
where $D_\text{cell}$ is the effective diffusivity produced by random swimming (Sec.~\ref{si:pecell}).

\subsection{Oxygen equation}\label{si:oxygen}

Dissolved oxygen spreads by molecular diffusion, with diffusivity $D_\text{oxy}$, is carried by the flow, and is consumed by the cells at a rate $\lambda_\text{dim}nc$ per unit volume, proportional to both the local cell density and the local oxygen concentration; $\lambda_\text{dim}$ is the per-cell uptake coefficient. The oxygen concentration $c$ therefore obeys
\begin{equation}
    \p_t c = D_\text{oxy}\bnabla^2 c - \bnabla\cdot(c\bu) - \lambda_\text{dim} n c.
\end{equation}

\subsection{Swimming velocity}\label{si:swim}

Cells swim upward (gravitaxis) and along the oxygen gradient toward a preferred oxygen level (aerotaxis):
\begin{equation}
    \vswim = V_g\,\ez + V_c\,h_C\,h_\nabla\,\hat{\bnabla}c,
\end{equation}
with $V_g$ the gravitactic speed, $V_c$ the maximum aerotactic speed, and $\hat{\bnabla}c=\bnabla c/|\bnabla c|$. The preference factor $h_C=(\cstar-c)/(|\cstar-c|+\cstar)$ changes sign at $c=\cstar$, driving cells onto the preferred oxygen level from either side; the saturation factor $h_\nabla=|\bnabla c|/(|\bnabla c|+\alphanab)$ bounds the aerotactic speed at large gradients ($h_\nabla=1/2$ at $|\bnabla c|=\alphanab$).

\subsection{Non-dimensionalization}\label{si:nondim}

\begin{table}[h]
\centering
\caption{Characteristic scales used to non-dimensionalize
Eqs.~(1)--(4) of the main text.}
\label{tab:si-scales}
\renewcommand{\arraystretch}{1.15}
\begin{tabular}{l l}
\toprule
Quantity & Characteristic scale \\
\midrule
Length       & $L_z$ (container height) \\
Velocity     & $V_c$ (aerotactic swimming speed) \\
Time         & $L_z/V_c$ \\
Cell density & $n_0$ (reference cell density) \\
Pressure     & $L_z\,n_0\,V_{\mathrm{cell}}\,\Delta\rho\,g$ \\
Oxygen       & $C_{\mathrm{sat}}$ (air-saturation concentration) \\
\bottomrule
\end{tabular}
\end{table}

We divide each variable by its scale in Table~\ref{tab:si-scales} (lengths by $L_z$, velocities by $V_c$, and so on) and, to keep the notation light, reuse the same symbols for the resulting dimensionless variables. Eq.~\eqref{eq:si-hs} then becomes
\begin{equation}\label{eq:si-hs-nd}
    \bu = -\frac{1}{\Sh}\left(\bnabla p + n\,\ez\right),
    \qquad
    \Sh = \frac{V_c}{V_\text{sed}}
        = \frac{12\,\mu V_c}{b^2 n_0 V_\text{cell}\Delta\rho\,g},
\end{equation}
where $V_\text{sed}=b^2n_0V_\text{cell}\Delta\rho g/(12\mu)$ is the speed at which the suspension's excess weight drives fluid through the gap, and the \emph{sedimentation number} $\Sh$ compares the swimming speed with $V_\text{sed}$. Taking the divergence of Eq.~\eqref{eq:si-hs-nd} and using $\bnabla\cdot\bu=0$ gives $\bnabla^2 p+\p_z n=0$; together with Eq.~\eqref{eq:si-hs-nd}, this is Eq.~(1) of the main text. The cell equation becomes
\begin{equation}
    \p_t n = \frac{1}{\Pecell}\bnabla^2 n
        - \bnabla\cdot\!\left[n\left(\bu+\vswim\right)\right],
    \qquad
    \Pecell = \frac{V_cL_z}{D_\text{cell}},
\end{equation}
and the oxygen equation
\begin{equation}
    \p_t c = \frac{1}{\Peoxy}\bnabla^2 c - \bnabla\cdot(c\bu) - \Lambda\,n\,c,
    \qquad
    \Peoxy = \frac{V_cL_z}{D_\text{oxy}}, \quad
    \Lambda = \frac{\lambda_\text{dim} n_0 L_z}{V_c}.
\end{equation}
The swimming velocity becomes $\vswim=\alphag\,\ez+h_C\,h_\nabla\,\hat{\bnabla}c$, with $\alphag=V_g/V_c$. Two further dimensionless parameters enter through $h_C$ and $h_\nabla$: the preferred oxygen level $\cstar$, divided by $C_\text{sat}$, and the gradient threshold $\alphanab$, divided by $C_\text{sat}/L_z$. Together with $\Sh$, $\Pecell$, $\Peoxy$, $\Lambda$, and $\alphag$, these are the parameters listed in Table~I of the main text.

\section{Parameter estimation}\label{si:estimation}

\subsection{Estimating \texorpdfstring{$\Pecell$}{Pe\_cell}}\label{si:pecell}

The cell P\'eclet number $\Pecell=V_cL_z/D_\text{cell}$ depends on the cell diffusivity, which we estimate by treating each cell's swimming as a random walk: a cell runs straight for a distance $L_\text{straight}$, taking a time $T_\text{straight}=L_\text{straight}/V_c$, before changing direction, so that $D_\text{cell}\sim L_\text{straight}^2/T_\text{straight}\sim L_\text{straight}V_c$. Under the microscope, \textit{Thiovulum} runs straight until it hits a wall; in the chamber these are the Hele-Shaw plates, so $L_\text{straight}\sim b$, and
\begin{equation}\label{eq:si-pe}
    D_\text{cell}\sim bV_c
    \quad\Longrightarrow\quad
    \Pecell = \frac{V_cL_z}{D_\text{cell}}\approx\frac{L_z}{b},
\end{equation}
a ratio that depends on the chamber geometry alone.

\subsection{Structure of the front: the cell-free gap, the band, and the
front's distance from the surface}\label{si:lambda}

Between the free surface and the anoxic interior lie two layers (main text, Fig.~1C): a \emph{cell-free gap} of thickness $H$, and beneath it the aerotactic \emph{band}, of thickness $\delta$. For a flat front at rest, oxygen diffusion in each layer balances consumption by the cells,
\begin{equation}\label{eq:si-balance}
    D_\text{oxy}\,c'' = \Gamma,
\end{equation}
where $\Gamma$ is the consumption rate per unit volume. The two layers differ only in $\Gamma$: $\Gamma=0$ in the cell-free gap, and $\Gamma=\lambda_\text{dim}\,n_b\,\cstar$ in the band, where we approximate the consumption as uniform and evaluate it at the preferred oxygen level on which the cells collect. Here $n_b$ is the cell density within the band.

\paragraph{The band: a parabolic profile determines $\delta$.} Integrating
Eq.~\eqref{eq:si-balance} twice, with $z$ measured downward from the top of the band,
\begin{equation}
    c(z) = \frac{\Gamma}{2D_\text{oxy}}z^2 + Az + B .
\end{equation}
The profile has three unknowns, $A$, $B$, and the band thickness $\delta$; $\delta$ is unknown because the band ends wherever the oxygen runs out, not at a prescribed depth. Three conditions close the problem,
\begin{equation}\label{eq:si-bandbc}
    c(0)=\cstar, \qquad c(\delta)=0, \qquad c'(\delta)=0 ,
\end{equation}
the last two imposed at the same, unknown depth. Both are needed: $c(\delta)=0$ says the oxygen is exhausted, and $c'(\delta)=0$ says no oxygen flux leaks further down; without $c'(\delta)=0$ the profile would continue into negative concentrations. The first condition gives $B=\cstar$, the third gives $A=-\Gamma\delta/D_\text{oxy}$, and substituting both into the second leaves $\cstar=\Gamma\delta^2/(2D_\text{oxy})$, so that
\begin{equation}\label{eq:si-delta}
    \boxed{\;\delta = \sqrt{\frac{2D_\text{oxy}\cstar}{\Gamma}}
                    = \sqrt{\frac{2D_\text{oxy}}{\lambda_\text{dim}\,n_b}}\;}
\end{equation}
The preferred oxygen level cancels: the band thickness is determined by the uptake coefficient and the cell density within the band, $n_b$, alone.

\paragraph{The cell-free gap: flux matching determines $H$.} In the cell-free
gap $\Gamma=0$, so the oxygen profile is linear. With $z$ now measured downward from the free surface, the profile's two constants follow from the concentrations at the two edges of the gap, $c(0)=C_\text{sat}$ at the surface and $c(H)=\cstar$ at the top of the band. Writing $\Delta C=C_\text{sat}-\cstar$,
\begin{equation}
    c(z) = C_\text{sat} - \frac{\Delta C}{H}\,z ,
    \qquad
    J = -D_\text{oxy}\,c'(z) = \frac{D_\text{oxy}\Delta C}{H} .
\end{equation}
Because nothing in the cell-free gap consumes oxygen, the same flux $J$ crosses every depth in the gap, and all of the oxygen it carries reaches the top of the band. In the band, by contrast, $c''>0$: the profile flattens with depth as the cells consume the flux, until its slope reaches zero at $z=\delta$. In steady state the band consumes oxygen exactly as fast as the cell-free gap delivers it,
\begin{equation}\label{eq:si-fluxmatch}
    \frac{D_\text{oxy}\Delta C}{H} = \lambda_\text{dim}\,n_b\,\cstar\,\delta ,
\end{equation}
and substituting Eq.~\eqref{eq:si-delta} into Eq.~\eqref{eq:si-fluxmatch},
\begin{equation}\label{eq:si-H}
    \boxed{\;H = \sqrt{\frac{D_\text{oxy}}{2\,\lambda_\text{dim}\,n_b}}\;
                 \frac{\Delta C}{\cstar}\;}
\end{equation}
which is Eq.~(11) of the main text, with $C_\text{sat}=1$ in dimensionless units. The front therefore sits closer to the surface the more oxygen the band consumes per unit volume. In Fig.~4C of the main text the measured $H$ falls as $n_b$ rises, but lies above the $n_b^{-1/2}$ scaling of Eq.~\eqref{eq:si-H} at intermediate densities, and the densest front breaks the trend. A pipette sample of cells drawn from so thin a layer also takes up some of the surrounding cell-poor fluid, which dilutes the sample by a margin that varies from one measurement to the next (main text, Sec.~III), so we do not infer an uptake coefficient from these data.

\subsection{Measured inputs and the simulation parameter values}\label{si:simparams}

The simulation parameters listed in the main text (Sec.~VI) are chosen to represent the experiment, not fitted to it. They are estimated from the following measured quantities: the swimming speed $V_c\approx600\,\mu$m\,s$^{-1}$, the gap $b=2\,$mm, the chamber height $L_z\approx7.6\,$cm, the cells' buoyant excess $\Delta\rho/\rho\approx0.05$--$0.1$, and the molecular oxygen diffusivity $D_\text{oxy}\approx2\times10^{-9}\,$m$^2$\,s$^{-1}$.

The cell P\'eclet number and the sedimentation number can be estimated directly from these measurements. By Eq.~\eqref{eq:si-pe}, $\Pecell\approx L_z/b\approx40$. The sedimentation number scales as $\Sh\propto1/(b^2n_0)$ and is of order unity at the experimental cell density, $n_0\sim10^{6}$--$10^{7}\,$cells\,mL$^{-1}$. We therefore take $\Pecell=50$ and $\Sh=1$, within an order-one factor of both estimates.

The oxygen P\'eclet number $\Peoxy$ and the consumption rate $\Lambda$ cannot be taken at their experimental values, because the front would then sit closer to the surface than the simulation resolves. In the experiment $\Peoxy=V_cL_z/D_\text{oxy}\approx2\times10^{4}$, and the front rests $0.1$--$0.25\,$mm below the surface (main text, Fig.~4C), under $1\%$ of the chamber height and too narrow to resolve. In dimensionless form, Eq.~\eqref{eq:si-H} reads
\begin{equation}
    \frac{H}{L_z} = \frac{1}{\sqrt{2\,\Peoxy\,\Lambda\,n_b/n_0}}\,\frac{1-\cstar}{\cstar},
\end{equation}
so the front's distance from the surface depends on $\Peoxy$ and $\Lambda$ only through their product. We therefore lower this product, taking $\Peoxy=5000$ and $\Lambda=0.1$, which places the front at a resolvable fraction of the domain. The values chosen preserve the ordering $\Peoxy\gg\Pecell$ of the experiment ($5000$ against $50$ here, $\sim\!2\times10^{4}$ against $\sim\!40$ in the chamber), so that oxygen still diffuses far more slowly than the cells spread.

\paragraph{Numerical implementation.} The direct simulations are discretized with a Fourier basis in the periodic horizontal direction ($N_x=100$) and a Chebyshev basis in the vertical ($N_z=600$), with boundary conditions enforced by the tau method and the fields advanced with a second-order IMEX Runge--Kutta scheme (RK222) under a CFL-limited adaptive time step.

\section{Linear stability analysis}\label{si:lsa}

We linearize the model of Sec.~II of the main text, in which the cells only swim upward, about the state in which the fluid is at rest, and solve the resulting eigenvalue problem numerically. Without oxygen or aerotaxis, the swimming velocity reduces to upward swimming at unit speed, $\vswim=\ez$ [Eq.~(8) of the main text], and with the fluid at rest ($\bu=0$) the cell equation has the steady-state solution
\begin{equation}
    \bar n(z) = \frac{\Pecell\,e^{\Pecell z}}{e^{\Pecell}-1},
    \qquad \bar n'(z) = \Pecell\,\bar n(z),
\end{equation}
in which the upward swimming flux balances the downward diffusive flux [Eq.~(9) of the main text; primes denote $d/dz$].

We add to this state a perturbation of horizontal wavenumber $k$, $(\tilde p,\tilde n,\tilde{\bu})(z)\,e^{ikx+\sigma t}$, and keep only terms linear in the perturbation. Eqs.~(1) and (2) of the main text then give
\begin{align}
    \tilde u_x &= -\tfrac{1}{\Sh}\,ik\,\tilde p,
    & \tilde u_z &= -\tfrac{1}{\Sh}\!\left(\tilde p' + \tilde n\right), \\
    0 &= \tilde p'' - k^2\tilde p + \tilde n', & & \\
    \sigma\,\tilde n &= \tfrac{1}{\Pecell}\!\left(\tilde n'' - k^2\tilde n\right)
        - \tilde n' - \bar n'(z)\,\tilde u_z, & &
\end{align}
with no flow through, and no cell flux across, the top and bottom boundaries: $\tilde u_z=0$ and $\tilde n'-\Pecell\,\tilde n=0$ at $z=0$ and $z=1$. The last term of the cell equation, $-\bar n'(z)\,\tilde u_z$, is the destabilizing coupling: a local cell excess $\tilde n>0$ drives a downflow through the buoyancy term in $\tilde u_z$, and the downflow carries cell-richer fluid down the steep base-state gradient $\bar n'=\Pecell\bar n$, raising $\tilde n$ further.

\begin{figure}[p]
\centering
\includegraphics[width=.6\textwidth]{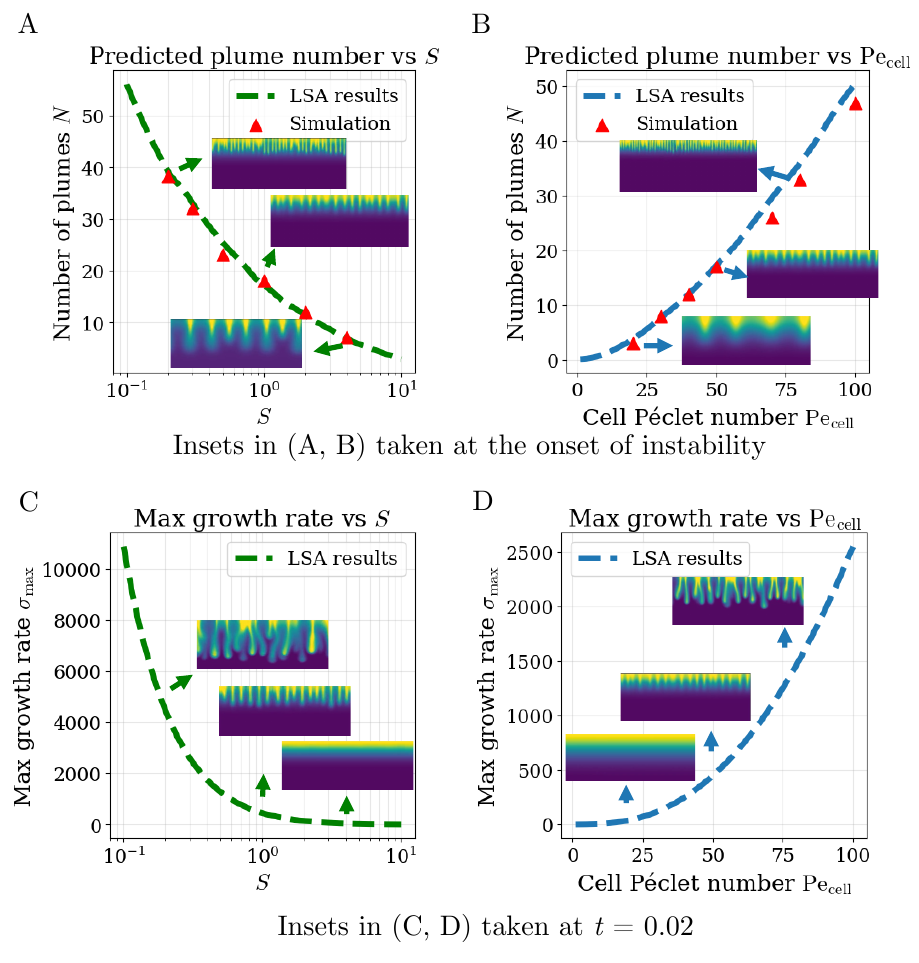}
\caption{\textbf{Linear stability analysis predicts the simulated plume number, and the predicted growth rate orders how fast the simulated pattern forms.} All simulations share the same domain width $L_x$, so the plume number measures the plume wavelength up to a constant factor. \textbf{(A,B)} Number of plumes $N=k_{\max}L_x/(2\pi)$ predicted by linear stability analysis (LSA; dashed curve) against $N$ measured in full nonlinear simulations (red triangles): (A) versus the sedimentation number $\Sh$ at fixed $\Pecell=50$, and (B) versus the cell P\'eclet number $\Pecell$ at fixed $\Sh=1$. $N$ decreases as $\Sh$ increases, because stronger swimming better resists the density-driven flow, and increases with $\Pecell$, because weaker diffusion lets finer gradients survive. The insets are snapshots of the simulated cell density taken \emph{at the onset of instability} at the indicated points, running from many fine plumes at small $\Sh$ or large $\Pecell$ to a few broad ones at large $\Sh$ or small $\Pecell$. \textbf{(C,D)} Maximum linear growth rate $\sigma_{\max}$ from the LSA over the same ranges, falling steeply with $\Sh$ (C) and rising steeply with $\Pecell$ (D). Here the insets show the \emph{same} simulations at a common time, $t=0.02$, rather than each at its own onset, so they compare how \emph{fast} the pattern forms. Where the predicted growth is slowest (largest $\Sh$, smallest $\Pecell$) no plumes have yet appeared; near the middle, $t=0.02$ catches them just after they form; and where growth is fastest (smallest $\Sh$, largest $\Pecell$) the plumes appeared early enough to be already coarsening, that is, merging into fewer and broader ones. Both observables, plume number (A,B) and growth rate (C,D), show the same trend: the instability weakens as $\Sh$ rises and strengthens as $\Pecell$ rises. The agreement between LSA and simulation in (A,B) confirms that the fastest-growing linear mode determines the plume number, which justifies comparing the LSA with the density and geometry sweeps of the main text (Fig.~2).}
\label{fig:lsa_sim}
\end{figure}

These equations form a generalized eigenvalue problem $\mathcal{L}\,\bm{\phi}=\sigma\,\mathcal{M}\,\bm{\phi}$ for the growth rate $\sigma$ and the perturbation $\bm\phi=(\tilde p,\tilde n,\tilde{\bu})$; $\mathcal{M}$ is singular because only the cell equation contains a time derivative. We expand the vertical dependence in $N_z=64$ Chebyshev polynomials, enforce the boundary conditions by the tau method, and solve the sparse problem by shift--invert around a sequence of target values of $\sigma$ between $0$ and $10^4$. We keep only finite eigenvalues with small imaginary part, $|\mathrm{Im}\,\sigma|<50$, which discards both the infinite eigenvalues that the singular $\mathcal{M}$ produces and spurious modes of the discretization. The growth rate at wavenumber $k$ is the largest real part among the eigenvalues at that $k$; its maximum over $k$, $\sigma_{\max}$, is reached at the fastest-growing wavenumber $k_{\max}$, which sets the plume wavelength $\lambda=2\pi/k_{\max}$, in units of $L_z$, and the number of plumes $N=k_{\max}L_x/(2\pi)$ across a domain of width $L_x$. We validate the predicted plume number against direct numerical simulation of the full nonlinear equations, all in a domain of the same width, and compare the predicted growth rate with how early the pattern appears in the same simulations, over ranges of $\Sh$ and $\Pecell$ comparable to the density and height sweeps of the main text (Fig.~\ref{fig:lsa_sim}). To compare with the experiments (main text, Fig.~2), we compute $N$ across the chamber width and convert it to a wavelength in the same way as the measured count, $\lambda=L_x/N$; the aspect ratio $L_x/L_z$ changes only in the height scan, where the chamber width is fixed.

\section{Isolating the oxygen-indicator signal from cell scattering}\label{si:unmix}

In the resazurin images of Fig.~6A of the main text, the red channel records two signals added together: red light from the dye, which marks oxygen, and light scattered by the cells. The cells scatter most strongly in green and blue, which is why they appear blue-green, but where they are dense they also brighten the red channel. They are densest in the sheets that outline the funnels, so the cells' contribution to the red channel falls on exactly the structures we want to examine, and the raw red channel cannot be read as a map of oxygen.

To separate the two signals, we assume that the cells' contribution to the red channel can be predicted at each pixel from the same pixel's green and blue values, by a linear relation with an offset. Writing $R$, $G$, and $B$ for the three channels,
\begin{equation}\label{eq:si-unmix}
    R = \alpha G + \beta B + \kappa + R_\text{dye}, \qquad R_\text{dye}\ge0,
\end{equation}
where $\alpha G+\beta B+\kappa$ is the cells' contribution, with $\kappa$ an offset common to all pixels, and $R_\text{dye}$ is the dye's contribution. Fitting $(\alpha,\beta,\kappa)$ by ordinary least squares would fail: pixels that also carry dye signal would pull the fitted relation upward, and subtracting it would remove part of the dye signal. We instead fit the \emph{lower edge} of the cloud of pixels in $(G,B,R)$, by quantile regression at level $\tau=0.1$ (the relation that $10\%$ of pixels fall below), solved by iteratively reweighted least squares on a subsampled grid of pixels. Pixels that contain cells but little oxygen make up this lower edge, so the edge traces the cells' contribution alone, and pixels above the edge carry dye signal. The fit therefore requires that, at every cell brightness present in the frame, some pixels are free of oxygen. Subtracting the fitted cell contribution from $R$ and setting negative values to zero,
\begin{equation}
    R_\text{dye} = \max\bigl(R-\alpha G-\beta B-\kappa,\ 0\bigr),
\end{equation}
leaves the dye signal, displayed in grayscale in Fig.~\ref{fig:unmix}, right, with its contrast stretched linearly so that the 2nd percentile of the frame is black and the 99.7th percentile is white. For the frame shown there, the fit gives $(\alpha,\beta,\kappa)=(0.062,\,0.145,\,-1.584)$.

The correction treats every pixel alike: from each pixel's red value it subtracts the part predicted by that pixel's green and blue values, with the same three coefficients everywhere and no information from neighboring pixels. Because each pixel is corrected on its own, the correction cannot move, blur, or sharpen any structure in the image; if the fitted coefficients are slightly off, the only consequence is a faint residual trace of the cell sheets. Because the contrast of each corrected frame is stretched separately, its gray levels are not calibrated: the image shows where oxygen is present and where it is not, but not how much oxygen there is.

\section{Supplementary movies}\label{si:movies}

Movies~S1--S5 and S8 are recordings of experiments, and Movies~S6, S7 and S9 are simulations. Unless noted otherwise, the recordings are dark-field timelapses acquired at one frame per second and played at $50\times$ real time. Movies~S2--S5 are the recordings from which the photographs in Fig.~2 of the main text were taken. Every chamber in Movies~S2--S5 was filled with deoxygenated water, so that oxygen entered only by diffusion through the free surface.

\paragraph{Movie S1: Bioconvection of \textit{Thiovulum} in an open
beaker.} A dense suspension viewed from above, recorded in color rather than dark field, with resazurin added to show oxygen: pink marks oxygenated water, and the cells appear as pale sheets. The sheets close around the oxygenated water into a three-dimensional network of funnels; the funnels imaged in the Hele-Shaw chamber (Fig.~1B of the main text) and in laser-sheet sections through an aquarium culture (Fig.~6A) are two-dimensional sections of such a structure.

\begin{figure}[p]
\centering
\includegraphics[width=\textwidth]{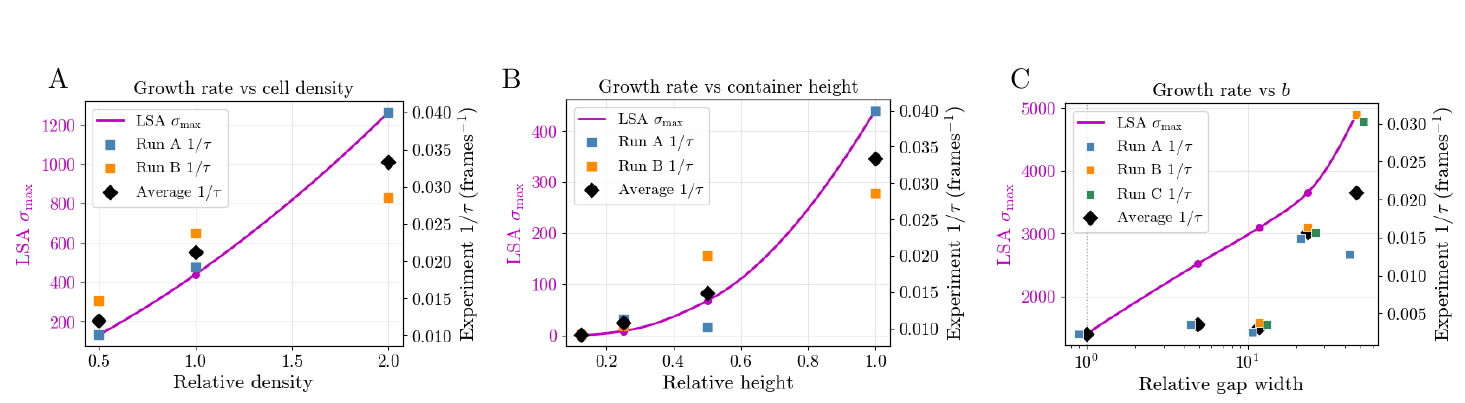}
\caption{\textbf{Upward swimming alone predicts the direction in which the onset rate changes.} Each panel compares the maximum linear growth rate $\sigma_{\max}$ from the LSA (magenta curve, left axis) with the experimentally measured inverse pattern-formation time $1/\tau$ (symbols, right axis, in frames$^{-1}$ at one frame per second), as a function of one of the three quantities swept in the main text. The formation time $\tau$ is the interval from a relatively uniform initial cell distribution to the emergence of a fully formed plume pattern. The only cell behavior the LSA retains is upward swimming (no aerotaxis, no gyrotaxis). The two axes are in different units and not on a common scale; the comparison tests only whether prediction and measurement change in the same direction. Why the measured onset is orders of magnitude slower than $\sigma_{\max}$ predicts is discussed in the main text (Sec.~V). \textbf{(A) Cell-density scan}, against the relative density $n_0/n_{0,\mathrm{ref}}$; blue and orange squares mark two individual runs and black diamonds their average. Onset quickens as the density rises: across the sweep $1/\tau$ increases by about a factor of three and $\sigma_{\max}$ by nearly an order of magnitude, as expected from the faster buoyancy-driven collapse at smaller $\Sh$. \textbf{(B) Height scan}, against the relative height $L_z/L_{z,\mathrm{ref}}$, with the same symbols as (A). Onset quickens in taller chambers: the averaged $1/\tau$ increases by roughly $3.5\times$, and $\sigma_{\max}$ by more than two orders of magnitude from a near-zero value in the shortest chamber, as expected from the larger $\Pecell$ (relatively weaker diffusion) of taller chambers. \textbf{(C) Gap-width scan}, against the relative gap width $b/b_{\mathrm{ref}}$ on a logarithmic axis; colored squares mark individual runs (three at the three widest gaps, one at the two narrowest) and black diamonds their average. Onset quickens as the gap widens: across the sweep $1/\tau$ increases by roughly $9\times$ and $\sigma_{\max}$ by about $3.5\times$. Unlike $\sigma_{\max}$, which rises steadily, the measured $1/\tau$ barely changes between $b/b_{\mathrm{ref}}\approx5$ and $12$ and rises steeply only at the two widest gaps.}
\label{fig:formation_time}
\end{figure}

\paragraph{Movie S2: Cell-density scan.} Three chambers of the same
geometry, loaded (left to right) at relative cell densities $n_0/n_{0,\mathrm{ref}}=2$, $1$ and $0.5$, the three densities of Fig.~2A. Denser suspensions shed plumes at a shorter wavelength (Fig.~2A) and shed them sooner (Fig.~\ref{fig:formation_time}A).

\paragraph{Movie S3: Chamber-height scan.} Four chambers of heights
$1$, $1/2$, $1/4$ and $1/8$ relative to the tallest (top to bottom). In taller chambers the front sheds plumes at a shorter wavelength (Fig.~2B) and sheds them sooner (Fig.~\ref{fig:formation_time}B).

\paragraph{Movie S4: Hele-Shaw gap-width scan.} Five chambers of gap width
$b=6$, $3$, $1.5$, $\sim\!0.75$ and $0.127\,\mathrm{mm}$. Narrowing the gap shortens the plume wavelength from $\sim\!2\,\mathrm{cm}$ to $\sim\!2\,\mathrm{mm}$ (Fig.~2C) and lengthens the formation time from $\sim\!50\,\mathrm{s}$ to $\sim\!7\,\mathrm{min}$ (Fig.~\ref{fig:formation_time}C).

\paragraph{Movie S5: Tilt-angle scan.} Four chambers tilted at
$\phi=0^\circ$, $30^\circ$, $45^\circ$ and $60^\circ$ from the vertical (left to right).
The labels in the movie give the angle from the horizontal, $90^\circ-\phi$.
Plumes form in all four;
at $30^\circ$ and $45^\circ$ the plume wavelength is shorter than in the vertical chamber (Fig.~2D).
The chamber lying flat ($\phi=90^\circ$), in which no plumes form, is not in this recording;
it is shown in the bottom frame of Fig.~2D.

\paragraph{Movie S6: Simulated front formation from an anoxic start.} The run of Fig.~3 of the main text ($\Sh=1$, $\Pecell=50$, $\Peoxy=5000$, $\Lambda=0.1$, $\alphag=0$, $\cstar=0.04$, $c_\mathrm{init}=0$), from $t=0$ to $20$: cell density $n$ (left) and oxygen concentration $c$ (right). Cell density is shown on a fixed scale from $0$ to $2$, and oxygen on a linear scale from $0$ to $0.1$, with higher values shown in the color for $0.1$. Red dashed curve: the $c=\cstar$ contour. The cells first gather against the free surface, then separate from it onto the $\cstar$ contour; the front sheds plumes that coarsen as they sink. Oxygen stays above the front, apart from faint traces, below $\cstar$, carried down in the plumes.

\paragraph{Movie S7: Simulated front formation and climbing from an oxic start.} The run of Fig.~4A of the main text (parameters as in Movie~S6 except $c_\mathrm{init}=1$), from $t=0$ to $250$, in the same layout as Movie~S6. The cell-density scale follows each frame, because the density near the bottom reaches $\sim\!16$ early in the run and falls to $\sim\!2$ once the front has climbed; oxygen is shown on the same fixed scale as in Movie~S6. The cells collect at the bottom, where a front forms and climbs toward the free surface while shedding plumes, and comes to rest at the same distance from the surface as in Movie~S6.

\paragraph{Movie S8: Front formation and climbing from an oxic start.} A chamber filled with a suspension pre-saturated with oxygen, recorded at one frame every $0.29\,$s and played at $50\times$ real time; the frames of Fig.~4B of the main text are taken from this recording. The cells first swim away from the oxygen-rich bulk and collect at the bottom of the chamber; a front then forms there, climbs toward the free surface while shedding plumes downward.

\paragraph{Movie S9: Plumes and funnels in the four model variants of Fig.~5.} The four runs of Fig.~5A--D of the main text ($\Sh=2$, $\Pecell=50$, $\Peoxy=5000$, $\cstar=0.04$, anoxic start), from $t=0$ to $15$, in the same layout and on the same color scales as the figure: in each pair, cell density $n$ (left) and oxygen concentration $c$ (right), with the $c=\cstar$ contour (red dashed curve) on the cell-density panels. (A) Aerotaxis only ($\alphag=0$): the front sheds cell-rich plumes that carry almost no oxygen. (B) With gravitaxis ($\alphag=0.1$): the descending structures open into funnels whose cores carry oxygen-rich water down. (C) As (B) with a tenfold higher consumption rate ($\Lambda=1$): the oxygen in the core is used up a short distance below the front. (D) As (B) without the repulsive branch of aerotaxis: oxygen-rich water is carried down, but the cells sink with it and no funnel forms.

\section{Supplementary figures}\label{si:figures}

\begin{figure}[p]
\centering
\includegraphics[width=.6\textwidth]{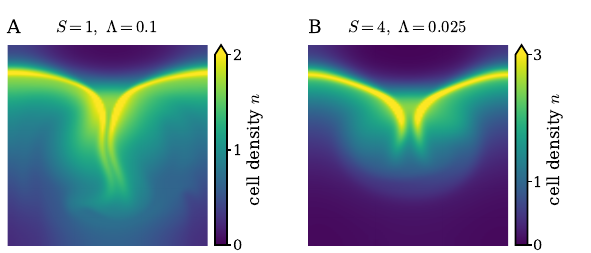}
\caption{\textbf{A more dilute suspension makes a wider funnel.} Simulated cell density $n$ at $t=20$ at two cell densities. Changing the density changes two dimensionless groups, $\Lambda\propto n_0$ and $\Sh\propto1/n_0$ (main text, Table~I). \emph{Left:} $\Sh=1$, $\Lambda=0.1$. \emph{Right:} the same suspension diluted fourfold, $\Sh=4$, $\Lambda=0.025$. All other parameters are $\Pecell=50$, $\Peoxy=5000$, $\alphag=0.1$, $\cstar=0.04$, as in Fig.~5B of the main text, which however uses $\Sh=2$; both runs start from an anoxic medium. Each panel has its own color scale. The diluted suspension consumes the oxygen that the front sends down more slowly, and its funnel opens wider. Because dilution also raises $\Sh$, this comparison does not isolate the consumption rate; Fig.~5C of the main text varies $\Lambda$ at fixed $\Sh$.}
\label{fig:density_funnel}
\end{figure}

\begin{figure}[p]
\centering
\includegraphics[width=.9\textwidth]{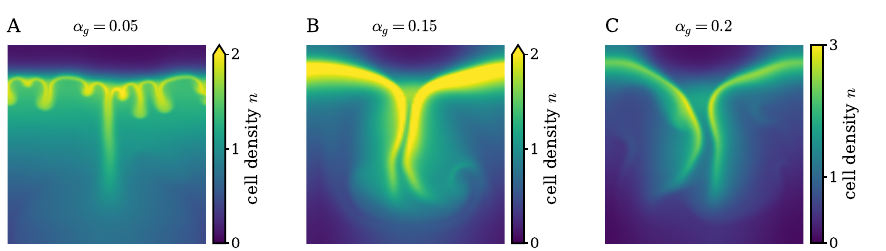}
\caption{\textbf{Stronger gravitaxis makes fewer and wider funnels.} Simulated cell density $n$ at $t=15$ for three gravitaxis strengths, $\alphag=0.05$, $0.15$ and $0.2$ (left to right); the case $\alphag=0.1$, between the first two, is the left panel of Fig.~\ref{fig:density_funnel}. All other parameters are $\Sh=1$, $\Pecell=50$, $\Peoxy=5000$, $\Lambda=0.1$, $\cstar=0.04$, with an anoxic start; each panel has its own color scale. At $\alphag=0.05$ the front sheds a row of narrow structures with no resolved core; at larger $\alphag$ the descending structures grow fewer and wider. Raising $\alphag$ lifts the oxygen level at the front, $C_\text{front}$ (Eq.~(12) of the main text), so the water sinking from the front carries more oxygen above $\cstar$ and the cell sheets settle further from the funnel's axis, widening the cell-free core.}
\label{fig:alphag_funnel}
\end{figure}

\begin{figure}[p]
\centering
\includegraphics[width=.9\textwidth]{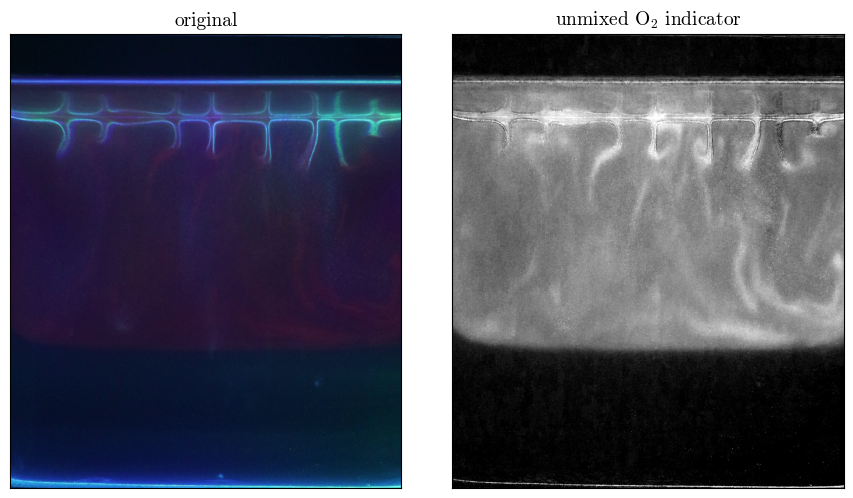}
\caption{\textbf{The dye signal alone, with the cells' contribution removed.} \emph{Left:} a laser-sheet section from the same scan as Fig.~6A of the main text, $0.75\,\mathrm{mm}$ from it, as recorded. \emph{Right:} the same frame after the cells' contribution to the red channel is subtracted by Eq.~\eqref{eq:si-unmix} (Sec.~\ref{si:unmix}), leaving only the red light from the dye, displayed in grayscale so that brightness marks where oxygen is present. The dark layer near the bottom is oxygen-poor water that contains sulfide diffusing up from the sulfidic agar. The funnel cores are bright, as are the filaments trailing below them, both of them streams of oxygen-rich water.}
\label{fig:unmix}
\end{figure}